\documentclass[11pt]{article}
\usepackage[english]{babel}
\usepackage[utf8]{inputenc}
\usepackage[authoryear]{natbib}
\usepackage{geometry}
\usepackage{adjustbox}
\usepackage{setspace}
\usepackage{fontawesome5} 
\usepackage{academicons}

\usepackage{amsmath}
\usepackage{amsfonts}
\usepackage{amsthm}
\usepackage{amssymb}
\usepackage{mathrsfs}
\usepackage{bbm}
\usepackage{amstext}
\usepackage{bm}
\usepackage{mathtools}
\usepackage{todonotes}
\usepackage{enumitem}

\theoremstyle{plain}

\theoremstyle{definition}

\DeclareMathOperator*{\argmin}{arg\,min}

\DeclareMathOperator{\diag}{diag}

\newcommand{\Op}{\mathcal{O}_p}

\newcommand{\mr}[1]{\mathrm{#1}}

\newcommand{\mc}[1]{\mathcal{#1}}

\newcommand{\mb}[1]{\mathbb{#1}}

\newcommand{\pconv}{\overset{p}{\to}}
\newcommand{\dconv}{\overset{d}{\to}}

\renewcommand{\hat}{\widehat}
\renewcommand{\tilde}{\widetilde}

\numberwithin{equation}{section}
\usepackage{chngcntr}
\counterwithin*{section}{part}
\usepackage{apptools}

\usepackage{multirow}
\usepackage{array}
\usepackage{rotating}
\usepackage{longtable}
\usepackage{float}
\usepackage{booktabs}
\usepackage{lscape}

\usepackage{caption}
\usepackage{subcaption}

\usepackage[ruled]{algorithm2e}

\usepackage{color}
\usepackage{graphicx}

\usepackage{xcolor}
\usepackage{listings}
\usepackage{alltt}

\definecolor{codegreen}{rgb}{0,0.6,0}
\definecolor{codegray}{rgb}{0.5,0.5,0.5}
\definecolor{codepurple}{rgb}{0.58,0,0.82}
\definecolor{backcolour}{rgb}{0.95,0.95,0.92}
\definecolor{red}{rgb}{0.8, 0, 0.2078}

\lstdefinestyle{mystyle}{
    backgroundcolor=\color{backcolour},   
    commentstyle=\color{codegreen},
    keywordstyle=\color{magenta},
    numberstyle=\tiny\color{codegray},
    stringstyle=\color{codepurple},
    basicstyle=\ttfamily\footnotesize,
    breakatwhitespace=false,         
    breaklines=true,    captionpos=b,                    
    keepspaces=true, numbers=left,                    
    numbersep=5pt, showspaces=false,                
    showstringspaces=false, showtabs=false, tabsize=2}
\usepackage{url}
\usepackage{hyperref}
\hypersetup{
    colorlinks=true,
    linkcolor=red, 
    filecolor=[rgb]{0.6000000, 0.1058824, 0.1176471}, 
    citecolor=blue, 
    linkbordercolor=[rgb]{1.0000000, 0.7803922, 0.1725490}, 
    citebordercolor=[rgb]{0.8666667, 0.6392157, 0.0000000}, 
    filebordercolor=[rgb]{1.0000000, 0.7803922, 0.1725490}, 
    urlbordercolor=[rgb]{1.0000000, 0.7803922, 0.1725490} 
}
\definecolor{myred}{rgb}{0.6000000, 0.1058824, 0.1176471}
\definecolor{mypurple}{rgb}{0.4588235, 0.05882352, 0.4274509}

\usepackage{rotfloat}
\usepackage{pdfpages}
\usepackage{indentfirst}

\allowdisplaybreaks
\begin{document}
\title{
    LASSO for Predictive Regression:\\ Evidence from the Chinese Stock Market\thanks{
      Zhan Gao: \protect\url{zhangao@smu.edu}; 
      Ziwei Mei: \protect\url{ziweimei@um.edu.mo};
      Zhentao Shi: \protect\url{zhentao.shi@cuhk.edu.hk};
      Wenyu Zhou: \protect\url{wenyuzhou@intl.zju.edu.cn}.
      Gao acknowledges partial support from the SMU University Research Council (URC) Grants. 
      Mei acknowledges partial financial support from the Start-up Research Grant (SRG) of the University of Macau (Project No.~SRG2025-00062-FBA). 
      Shi acknowledges partial financial support from the National Natural Science Foundation of China (Project No.~72425007).
      Zhou acknowledges partial financial support from the National Natural Science Foundation of China (Project No.~72573153).
  }
}
\author{Zhan Gao$^{a}$, Ziwei Mei$^{b}$, Zhentao Shi$^{c}$, Wenyu Zhou$^{d}$
\\
\\
$^{a}$Department of Economics, Southern Methodist University \\
$^{b}$Faculty of Business Administration, University of Macau\\
$^{c}$Department of Economics, The Chinese University of Hong Kong\\
$^{d}$International Business School, Zhejiang University}

\date{}

\maketitle
\begin{abstract}
This paper reviews recent LASSO theory for predictive regressions with high dimensionality, and evaluates its practical implications. In the empirical application, we forecast the return on the Shanghai Stock Exchange Composite Index using macroeconomic predictors and signals aggregated from firm characteristics. LASSO outperforms alternative methods in various designs. Our inference procedure identifies dividend yield as a salient predictor, while other signals are informative only in some specific time periods. The results show that predictor scaling and persistence are central to regularized return prediction, and that prediction, inference, and variable selection call for different LASSO procedures.

\end{abstract}


\thispagestyle{empty}
\newpage \setcounter{page}{1}

\section{Introduction}
\label{sec:introduction}

Forecasting aggregate stock returns is one of the most important use cases of predictive regressions. The classical predictive regressions work with a relatively small collection of valuation ratios, interest-rate variables, and macroeconomic indicators. 
Contemporary datasets are much richer. Firm characteristics, trading measures, technical signals, and other variables can generate hundreds of candidate predictors, while the available time series remains comparatively short \citep{GuKellyXiu2020,LeippoldWangZhou2021}. The resulting high-dimensional predictive regression then combines two essential difficulties. First, the number of predictors can be comparable to or larger than the sample size, and ordinary least squares (OLS) is then unstable or infeasible, making regularization indispensable. Second, stationary and highly persistent regressors coexist. The complication of mixed persistence brings additional challenges for theoretical justifications of regularization methods.

LASSO \citep{Tibshirani1996} has become an off-the-shelf strategy in this data-rich environment because it regularizes estimation and selects variables in a single optimization problem. Follow-up work on debiased inference has established asymptotically valid inference for high-dimensional regressions by correcting LASSO's shrinkage bias. These theories developed for cross-sectional data, however, do not carry over mechanically to high-dimensional predictive regressions with mixed persistence. First, a unit-root or local unit-root regressor has divergent sample variation, unlike a stationary regressor; a common penalty applied to variables in their original units cannot accommodate these different orders. Second, high persistence leads to nonstandard, non-normal limit distributions, thereby invalidating conventional inference \citep{Stambaugh1999}. Finally, cointegrated predictors are individually nonstationary but jointly contain stationary directions. A coordinatewise penalty that responds to their marginal nonstationarity does not preserve the predictive cointegrating relation. Thus, a proper LASSO procedure for predictive regressions must account for
scaling, persistence, and cointegration.

This paper has two objectives. First, we provide a unified account of recent LASSO theory for predictive regressions. The results reviewed here span high-dimensional estimation with mixed roots \citep{MS2024}, debiased inference for high-dimensional predictive regressions robust to high persistence \citep{GLMS2026}, and variable selection in the presence of unit roots and cointegration \citep{LSG2022}. Organizing these results around the distinct goals of prediction, inference, and variable selection reveals that no single LASSO variant is best suited to every task. Second, we illustrate the practical implications of LASSO for predictive regressions using monthly data from the Chinese stock market. The application forecasts the one-month-ahead return on the Shanghai Stock Exchange (SSE) Composite Index from both a conventional macroeconomic predictor set and a high-dimensional collection of aggregate firm-characteristic signals. The same data allow us to examine variable selection, persistence-robust inference, and possible changes in the composition of return predictability over time. We complement the discussion with practical guidelines and use the open-source \texttt{R} package \texttt{LasForecast}, which produces the empirical results throughout this paper.

The theoretical synthesis delivers three messages. The first concerns estimation and prediction. Plain LASSO (Plasso) applies a common penalty to coefficients expressed in the original units of the regressors. With both stationary and persistent predictors, a penalty large enough to control the persistent block overly shrinks the stationary block, while a penalty small enough for the stationary block fails to regularize the persistent one. Standardized LASSO (Slasso) instead weights each coefficient by the sample standard deviation of its regressor. This transformation places the two persistence classes on comparable scales and restores high-dimensional consistency, even when the number of predictors exceeds the sample size \citep{MS2024}. Standardization is therefore an econometric requirement in the mixed-root model.

The second involves inference. LASSO estimates carry regularization bias, and conventional desparsification does not eliminate the nonstandard distribution induced by a persistent endogenous predictor. The IVX-desparsified LASSO (XDlasso) of \citet{GLMS2026} combines a one-step LASSO bias correction with a mildly integrated score built from the self-generated instrument (IVX) of \citet{PhillipsMagdalinos2009}. An auxiliary Slasso decorrelates that score from the high-dimensional controls when necessary. The resulting $t$- and Wald statistics have standard limiting distributions for stationary and local unit-root target regressors without requiring the researcher to classify their persistence in advance. XDlasso consequently separates two empirical questions that are often conflated: whether a large information set forecasts well as a whole, and whether a particular variable has a statistically reliable conditional predictive coefficient.

The third message is about variable selection. In fixed dimension, adaptive LASSO (Alasso) uses an initial consistent estimator to construct coefficient-specific penalty weights and can recover the active set when stationary and non-cointegrating unit-root regressors coexist \citep{LSG2022,Zou2006}. Cointegration disrupts full selection consistency because the initial estimator converges more slowly along the stationary cointegrating direction than it does for an isolated unit root. The \emph{twin adaptive LASSO} (TAlasso) in \citet{LSG2022} applies a second adaptive step after the first-stage selection, removing inactive variables whose cointegrating ties have been broken and restoring the oracle property. This result also marks an important boundary of the current theory: TAlasso's selection consistency holds in low dimensions, while variable selection with both high dimensionality and cointegration remains unresolved.

Our empirical analysis makes these distinctions concrete. The low-dimensional design uses eleven macroeconomic predictors observed from January 2002 through December 2025. The high-dimensional design uses 264 predictors obtained by aggregating firm characteristics through their value-weighted means, cross-sectional dispersions, and long--short spreads. Its balanced sample runs from December 2004 through December 2025. In each design, we generate one-month-ahead forecasts from rolling 120-month estimation windows and choose penalty parameters by blocked cross-validation. We compare Plasso, Slasso, and their ridge counterparts; in the low-dimensional design we also consider Alasso, TAlasso, and unrestricted OLS. We then use XDlasso to conduct inference on economically prominent characteristics while retaining the rest of the 264-variable information set as controls.

We have the following empirical observations. First, scale adjustment is important for forecasting. With the macroeconomic predictors, Slasso is the only method to beat the prevailing-mean forecast over the full evaluation period. With the 264 characteristic-based predictors, standardized ridge (SRidge) performs best over the full period, while Slasso is the only method to outperform the benchmark from January 2020 onward. The plain version of each penalty has a negative out-of-sample $R^2$.
Moreover, Plasso concentrates on the predictors with the largest sample variation, whereas Slasso selects a broader mix of valuation, variance, inflation, and interest-rate variables. This contrast highlights the necessity of scaling.

Next, XDlasso identifies dividend yield as the most systematic conditional predictor in the full sample. Its value-weighted, dispersion, and long--short coefficients are all positive and individually significant. Most other findings are specific to one aggregation of a characteristic, highlighting the distinct information contained in the level, dispersion, and tails. 

\medskip
\noindent \textbf{Literature review}. This paper connects several strands of the literature. The first studies return predictability with persistent regressors and develops inference robust to near-unit roots and predictor endogeneity \citep{Stambaugh1999,CampbellYogo2006,KostakisMagdalinosStamatogiannis2015,PhillipsLee2016}. The second develops regularization for high-dimensional time series, including dependent stationary data, unit roots, and cointegration \citep{Kock2016,MedeirossMendes2016,SmeeeksWijler2018,Koo2020,SmeeeksWijler2021,Adamek2023}. 
Furthermore, empirical asset pricing with large panels of firm characteristics has proved useful for forecasting returns and summarizing the cross-section in the United States \citep{GuKellyXiu2020}, while \citet{LeippoldWangZhou2021} document the value of machine learning for Chinese stock returns. Our application differs in its target and emphasis: it converts the cross-section of Chinese firm characteristics into aggregate time series predictors of the SSE Composite return and uses that setting to evaluate the consequences of scale and persistence for regularized prediction and inference. In doing so, it also complements research on China-specific return signals and market structure \citep{PanTangYuXu2016,LiuStambaughYuan2019,LiuZhouZhu2020,HeWangZhu2023}.

\medskip
\noindent \textbf{Layout and notation}. Section~\ref{sec:theory} presents the predictive regression and reviews the relevant LASSO variants. Section~\ref{sec:empirical} describes the Chinese-market data and reports the empirical results. 
Throughout, $n$ denotes the time series sample size, $p$ the number of candidate predictors, and $s$ the number of nonzero coefficients. For a vector $a$, we use $\|a\|_q$ to denote its $\ell_q$ norm, and $|\mc{A}|$ denotes the cardinality of an index set $\mc{A}$. We use $I(0)$ and $I(1)$ for stationary and unit-root processes, respectively. $\Op(\cdot)$ denotes stochastic order, and $\pconv$ and $\dconv$ denote convergence in probability and in distribution, respectively.

\section{LASSO Variants for Predictive Regressions}
\label{sec:theory}

\subsection{Predictive Regression}
\label{sec:model}

Consider the linear predictive regression
\begin{equation}\label{eq:model}
  y_t = \alpha^* + W_{t-1}^\top \theta^* + u_t, \quad t = 1, \ldots, n,
\end{equation}
where $y_t$ is the target variable (e.g., stock excess return), $W_t = (X_t^\top, Z_t^\top)^\top$ is a $p$-dimensional vector of predictors observed at time $t$, $\theta^* = (\beta^{*\top}, \gamma^{*\top})^\top \in \mb{R}^p$ is the true coefficient vector, and $u_t$ is the prediction error. 
The $p_z \times 1$ vector $Z_t = (z_{1,t}, \ldots, z_{p_z,t})^\top$ collects stationary ($I(0)$) predictors.  
The $p_x \times 1$ vector $X_t = (x_{1,t}, \ldots, x_{p_x,t})^\top$ collects persistent predictors, each following a local unit root process 
\begin{equation}\label{eq:LUR}
  x_{j,t} = \rho_j^* \, x_{j,t-1} + e_{j,t} \quad \mbox{ for } j = 1, \ldots, p_x, 
\end{equation}
where $\rho_j^* = 1 + \frac{c_j^*}{n}$ and $e_{j,t}$ is the innovation. Common persistent predictors include the dividend-price ratio, the earnings-price ratio, and the term spread.

In the era of big data, the set of candidate predictors for the equity premium has grown well beyond the handful of valuation ratios and interest rate variables of the classical literature \citep{WelchGoyal2008, GoyalWelchZafirov2024}. Macroeconomic aggregates, firm characteristics, technical indicators, and text-based sentiment measures now supply dozens, even hundreds, of potential regressors \citep{GuKellyXiu2020, LeippoldWangZhou2021}, whereas the span of usable time series remains comparatively short. The number of predictors $p$ is therefore large relative to the sample size $n$ and may even exceed it, which renders OLS ill behaved or infeasible. 
This data-rich environment corresponds to the \textit{high-dimensional asymptotic regime} adopted in the theory, in which the dimension grows with the sample size, $p = p(n) \to \infty$ and possibly $p > n$, while the coefficient vector $\theta^*$ is \textit{sparse}, carrying only $s = |\{j : \theta_j^* \neq 0\}|$ nonzero entries.

\subsection{LASSO}
\label{sec:estimators}

In this paper, we focus on LASSO-type regularized estimators. 
The predictors are stacked into the $n \times p$ matrix $W = (W_0, \ldots, W_{n-1})^\top$ and the responses into $y = (y_1, \ldots, y_n)^\top$. For simplicity, $y$ and each column of $W$ are demeaned throughout, which profiles out the unpenalized intercept $\alpha^*$, and we continue to denote $y$ and $W$ for these centered variables.

\medskip
\noindent\textbf{Plain LASSO (Plasso).} The Plasso estimator \citep{Tibshirani1996} solves
\begin{equation*}
  \hat\theta^P = \argmin_{\theta} \left\{
    \frac{1}{n} \|y - W\theta\|_2^2 + \lambda \|\theta\|_1
  \right\},
\end{equation*}
where $\lambda > 0$ is a tuning parameter and $\|\theta\|_1 = \sum_{j=1}^p |\theta_j|$. Plasso applies a uniform penalty, controlled by \(\lambda \),  to every coefficient, regardless of the scale or persistence of the corresponding regressor, and is therefore \textit{not} scale-invariant: rescaling a regressor $w_j$ by a constant changes its estimate disproportionately. Under mixed roots this is damaging, since the sample standard deviation of a persistent regressor is of order $\sqrt{n}$ against $O(1)$ for a stationary one; a single uniform penalty cannot then serve both regressor types at once \citep[Remark~11]{MS2024}.

\medskip
\noindent\textbf{Standardized LASSO (Slasso).} To keep the in-sample fit invariant to the scale of the regressors, a common practice is to standardize each regressor by its sample standard deviation. This is also the default option in the popular \texttt{R} package \texttt{glmnet}. Define $\hat\sigma_j = \sqrt{n^{-1} \sum_{t=1}^n (w_{j,t-1} - \bar w_j)^2}$ and the diagonal matrix $D = \diag(\hat\sigma_1, \ldots, \hat\sigma_p)$. The Slasso estimator is
\begin{equation}\label{eq:slasso}
  \hat\theta^S = \argmin_{\theta} \left\{
    \frac{1}{n} \|y - W\theta\|_2^2 + \lambda \|D\theta\|_1
  \right\}.
\end{equation}
Because $\hat\sigma_j$ absorbs the marginal variation of regressor $j$, the effective penalty $\lambda \hat\sigma_j |\theta_j|$ is commensurate across regressor types. For a local unit root regressor, $\hat\sigma_j / \sqrt{n}$ converges in distribution to a non-degenerate random variable. This standardization aligns the magnitudes of the persistent and stationary components, which is precisely the scale invariance that Plasso lacks.

\subsection{Consistency in High Dimension}
\label{sec:consistency}

Though the theoretical properties of the LASSO estimator are well studied in the cross-sectional setting with independently and identically distributed (i.i.d.)~data, predictive regressions depart from it in the presence of nonstationary regressors. \citet{MS2024} confront the challenge and extend the high-dimensional consistency theory to the mixed-root model with both unit roots and stationary regressors, in which $p$ may exceed $n$. \citet{GLMS2026} further extend the consistency results to local unit roots as in (\ref{eq:LUR}).

The rate of convergence of LASSO is governed by two building blocks, the \textit{deviation bound} (DB) and the \textit{restricted eigenvalue} (RE), as established in \citet{BickelRitovTsybakov2009} in the cross-sectional setting. The DB controls the magnitude of the cross-product between the scaled regressors and the error term, $\|n^{-1}\sum_{t=1}^n H^{-1} W_{t-1} u_t\|_\infty$, where $H$ is a scaling matrix, equal to $I_p$ for Plasso and $D$ for Slasso. 
The tuning parameter $\lambda$ must dominate this quantity to prevent overfitting, while an excessively large  $\lambda$ will cause underfitting. The DB condition provides a theoretical justification for an appropriate rate of the tuning parameter, and numerical exercises in the literature have documented the satisfactory performance of commonly used data-driven tuning selection (e.g., blocked cross-validation).

The RE condition is more challenging. For a positive semi-definite matrix $\Sigma$ and scaling matrix $H$, the RE is defined as
\begin{equation*}
  \kappa_H(\Sigma, L, s) := \inf_{\delta \in \mc{R}(L,s)}
  \frac{\delta^\top H^{-1}\Sigma H^{-1}\delta}{\delta^\top \delta},
\end{equation*}
where $\mc{R}(L,s) = \{\delta \in \mb{R}^p \setminus \{0\} : \|\delta_{\mc{M}^c}\|_1 \leq L \|\delta_{\mc{M}}\|_1, |\mc{M}| \leq s\}$ is the restricted cone. The RE characterizes the curvature of the Gram matrix and thus enters the denominator of the convergence rate. As a result, the RE must not shrink to zero too fast for LASSO to be consistent.

In cross-sectional settings with i.i.d.~data, the sample Gram matrix $\hat\Sigma = W^\top W/n$ converges to a deterministic positive definite matrix, and the RE is therefore bounded below by a constant. This result does not apply to persistent data. Under unit roots, $n^{-1}\hat\Sigma$ converges instead, entrywise, to a \textit{random} stochastic integral $\int_0^1 \bar{\mc{B}}(r)\bar{\mc{B}}(r)^\top \, dr$, where $\bar{\mc{B}}(r) = \mc{B}(r) - \int_0^1 \mc{B}$ is a demeaned vector Brownian motion. The diagonal entries of this integral are non-negative and continuously distributed, with non-trivial probability in a neighborhood of zero. As the dimension $p$ grows, the minimum diagonal entry tends toward zero, causing the RE to shrink.

Since the RE appears in the denominators of the LASSO error bounds, 
we need a reasonable lower bound on the RE under growing $p$ with mixed roots. \citet{MS2024} and \citet{GLMS2026} show that the RE for the standardized regressors converges to zero at a sufficiently slow rate 
$\hat\kappa_D \geq \frac{c_\kappa}{s(\log p)^4},
$
where $D$ is the diagonal matrix for standardization. Therefore, the consistency of Slasso is still guaranteed when the sparsity index $s$ is far smaller than the sample size $n$. 
For unit roots, \citet[Theorem 3]{MS2024} establish that  
\begin{align}
  \frac{1}{n}\|W(\hat\theta^S - \theta^*)\|_2^2 & = \Op\bigg(\frac{s^2}{n}(\log p)^{7+1/r}\bigg), \notag \\
  \left\lVert \hat{\beta} ^{S} - \beta ^{*} \right\rVert _{q} + 
  \sqrt{\frac{\log p}{n} }   \left\lVert \hat{\gamma} ^{S} - \gamma ^{*} \right\rVert _q & =
  \Op \left( 
    \frac{s^{(5-q)/{2}}}{n} \left( \log p \right) ^{6 + \frac{1}{2r}}
   \right),\quad q=1,2, \label{eq:super-consistency}
\end{align} 
where $r>0$ measures the decay rate of the strong mixing coefficients of the stationary components; specifically, $r=\infty$ for i.i.d.\ sequences and $r=1$ for stationary ARMA processes. In the rate of convergence, the extra factor relative to the i.i.d.\ rate $s(\log p)/n$ has two sources: an additional power of $s$ from the nonstationary RE, already present for Plasso, and the additional logarithmic powers that reflect the randomness in $\hat\sigma_j$ for the nonstationary components. In addition, \eqref{eq:super-consistency} shows that \(\hat{\beta} ^{S}\) for unit roots is super-consistent and \(\hat{\gamma} ^{S}\) for stationary regressors maintains the \(\sqrt{n} \) rate, up to logarithmic terms, which echoes the classical asymptotic theory of time series regression in low dimension. \citet{GLMS2026} obtain parallel convergence rates for local unit roots.

\subsection{IVX-Desparsified Inference}
\label{sec:inference}

Given the convergence rate of Slasso, a natural next question concerns statistical inference: can we test hypotheses on the predictability coefficients $\theta_j^*$ in \eqref{eq:model}? Two biases stand in the way, the regularization bias inherent in the LASSO and the Stambaugh bias carried by persistent regressors. \citet{GLMS2026} develop the IVX-desparsified LASSO (XDlasso), which handles both biases and restores the asymptotic normality needed for the $t$-test or the Wald test. We take the two biases in turn.

For i.i.d.\ data, 
\citet{ZhangZhang2014} and \citet{vandeGeer2014} propose the desparsified LASSO for asymptotically valid inference. For a target coordinate $j$, it augments $\hat\theta_j^S$ with a one-step correction built from a score vector $r_{j,t}$:
\begin{align*}
  \hat\theta_j^{(\mr{d})}
  &= \hat\theta_j^S + \frac{\sum_{t=1}^n r_{j,t-1}\, \hat u_t}{\sum_{t=1}^n r_{j,t-1}\, w_{j,t-1}} \\
  &= \theta_j^*
  + \underbrace{\frac{\sum_{t=1}^n r_{j,t-1}\, u_t}{\sum_{t=1}^n r_{j,t-1}\, w_{j,t-1}}}_{\mr{N}_j}
  + \underbrace{\frac{\sum_{t=1}^n r_{j,t-1}\, W_{-j,t-1}^\top(\theta_{-j}^* - \hat\theta_{-j}^S)}
    {\sum_{t=1}^n r_{j,t-1}\, w_{j,t-1}}}_{\mr{B}_j},
\end{align*}
where $\hat u_t = y_t - W_{t-1}^\top \hat\theta^S$ is the Slasso residual and $W_{-j,t-1}$ collects the regressors other than $w_j$; the second line substitutes $\hat u_t = u_t - W_{t-1}^\top(\hat\theta^S - \theta^*)$, whose $w_{j,t-1}$ term cancels $\hat\theta_j^S$ and leaves $\theta_j^*$. Here $\mr{N}_j$ is the noise component that determines the asymptotic distribution, while $\mr{B}_j$ represents the bias arising from the estimation error of $\hat\theta_{-j}^S$. 
Valid inference using the debiased estimator $\hat\theta_j^{(\mr{d})}$ requires that (i) $\mr{N}_j$ is asymptotically normal, and (ii) $\mr{B}_j$ is negligible relative to the standard error.


Persistence disrupts both requirements. First, when $w_{j,t}$ is a local unit root, the persistent score $r_{j,t-1}$ drives $\mr{N}_j$ to a non-pivotal functional of Brownian motion rather than a Gaussian law \citep{Phillips2015}, so (i) fails. Second, the auxiliary regression that defines the score is itself a spurious regression \citep{Phillips1986}, and therefore the residual $r_{j,t-1}$ remains highly correlated with the nonstationary components in $W_{-j,t-1}$. This makes the bias term $\mr{B}_j$ non-negligible after standardization even if $\hat\theta_{-j}^S$ consistently estimates $\theta^*_{-j}$, thereby violating (ii). 

Since the difficulty is caused by persistence, a natural remedy is to temper the persistence of the score. The instrument is the IVX transform \citep{PhillipsMagdalinos2009}, a self-generated series built from the first differences of $w_{j,t}$ as
\begin{equation}\label{eq:ivx}
  \zeta_{j,t} = \sum_{s=1}^t \rho_\zeta^{t-s}\, \Delta w_{j,s},
\end{equation}
where \(\rho_\zeta = 1 -  C_\zeta / n^\tau \), 
with user-chosen constants $C_\zeta > 0$ and $\tau \in (0,1)$. \citet{GLMS2026} recommend  $\tau = 1/2$, which allows the largest sparsity level. The AR(1) coefficient $\rho_\zeta$ approaches unity at the slower rate $n^{-\tau}$ compared with the $n^{-1}$ rate of a local unit root, rendering $\zeta_{j,t}$ \textit{mildly integrated}. When $w_{j,t}$ is a local unit root, the reduced persistence restores (i) by recovering the asymptotic normal distribution, and it alleviates the violation of (ii) by weakening the correlation between the score and the nonstationary regressors in $W_{-j,t-1}$. Albeit less persistent than a local unit root, the instrument is still more persistent than a stationary process and therefore achieves faster convergence than the latter while avoiding the non-pivotal behavior of the former.

For bias correction, we then replace the dependent variable $w_{j,t-1}$ of the auxiliary regression with the standardized IVX series $\tilde\zeta_{j,t-1}$. Specifically, define $\tilde\sigma_j$ as the sample standard deviation of $\zeta_{j,t}$, and $\tilde\zeta_{j,t} = \zeta_{j,t} / \tilde\sigma_j$. The standardization unifies the scale of the instrument regardless of whether $w_{j,t}$ is stationary or persistent. The score for bias correction is then constructed as 
\begin{equation}\label{eq:auxlasso}
\begin{gathered}
  \hat r_{j,t} = \tilde\zeta_{j,t} - W_{-j,t}^\top \hat\varphi^{(j)} \mbox{ where }
  \hat\varphi^{(j)} = \argmin_{\varphi} \bigg\{
    \frac{1}{n} \sum_{t=1}^n \big( \tilde\zeta_{j,t-1} - W_{-j,t-1}^\top \varphi \big)^2
    + \mu_j \sum_{k \neq j} \hat\sigma_k |\varphi_k| \bigg\}, 
\end{gathered}
\end{equation}
with tuning parameter $\mu_j$ and the same standardizing weights $\hat\sigma_k$ as the Slasso in \eqref{eq:slasso}; the projection partials out the leftover correlation and recovers (ii).

The XDlasso procedure of \citet{GLMS2026} is summarized below.
\begin{enumerate}
  \item Obtain the Slasso estimator $\hat\theta^S$ from \eqref{eq:slasso} and save the residual $\hat u_t = y_t - W_{t-1}^\top \hat\theta^S$ together with $\hat\sigma_u^2 = n^{-1}\sum_{t=1}^n \hat u_t^2$.
  \item Form the standardized IVX instrument $\tilde\zeta_{j,t}$ as in \eqref{eq:ivx}.
  \item Run the auxiliary Slasso \eqref{eq:auxlasso} of $\tilde\zeta_{j,t-1}$ on $W_{-j,t-1}$ to obtain the score $\hat r_{j,t}$.
  \item Compute the bias-corrected estimator and its standard error under homoskedasticity,
  \begin{equation*}
    \hat\theta_j^{XD} = \hat\theta_j^S
    + \frac{\sum_{t=1}^n \hat r_{j,t-1}\, \hat u_t}{\sum_{t=1}^n \hat r_{j,t-1}\, w_{j,t-1}},
    \quad
    \hat\omega_j^{XD} = \frac{\hat\sigma_u \sqrt{\sum_{t=1}^n \hat r_{j,t-1}^2}}
      {\big|\sum_{t=1}^n \hat r_{j,t-1}\, w_{j,t-1}\big|}.
  \end{equation*}
  \item Form the statistic $t_j^{XD} = (\hat\theta_j^{XD} - \theta_{0,j}) / \hat\omega_j^{XD}$ and compare it with the standard normal critical value.
\end{enumerate}

Steps~1--5 replace the generic score $r_{j,t}$ with $\hat r_{j,t}$. The IVX-based score renders $\mr{N}_j$ normal and $\mr{B}_j$ negligible.
With both biases neutralized, under regularity conditions the $t$-statistic asymptotically attains a standard normal distribution
\[
  t_j^{XD} = \frac{\hat\theta_j^{XD} - \theta_j^*}{\hat\omega_j^{XD}} \dconv \mc{N}(0,1).
\] 
This result validates the usual normal-based $t$-test for the coefficient of any single regressor, persistent or stationary, without prior knowledge of the regressor's root. 

A Wald statistic for joint inference can be constructed analogously. Its chi-square limit enables a joint test of predictability across multiple regressors. Since the same IVX construction underlies every coordinate, the tested set may mix persistent and stationary regressors freely, so the joint test remains agnostic about the persistence of the regressors of interest.

\subsection{Variable Selection}
\label{sec:selection}

Sections~\ref{sec:consistency} and \ref{sec:inference} establish that LASSO can consistently estimate and conduct inference on coefficients in high-dimensional predictive regressions. We now turn to a finer property: can LASSO correctly select the set of active predictors?  \citet{LSG2022} study this question in the low-dimensional framework ($p$ fixed, $n \to \infty$).

In the context of predictive regression with mixed roots, \citet[Corollary~1]{LSG2022} show that Plasso faces a trade-off in the order of $\lambda$, dictated by the split between \textit{slow} coefficients, those on stationary regressors that converge at the $\sqrt{n}$ rate, and \textit{fast} coefficients, those on isolated unit root regressors that converge at the $n$ rate. When $n\lambda \to \infty$ with $\lambda = o(n^{-1/2})$, Plasso reproduces the OLS limit and screens nothing. The order $n^{-1/2}$ for $\lambda$ is the threshold at which screening of the slow coefficients switches on, yet the same penalty never screens the fast coefficients. Pushing $\lambda$ beyond $n^{-1/2}$ only drags down the convergence of the slow coefficients, still without screening the fast ones. No single rate screens both groups while preserving consistent estimation. 

Slasso's scale standardization addresses the scale imbalance behind Plasso's dilemma: rescaling each regressor by its sample standard deviation $\hat\sigma_j$ equalizes the disparate scales of the stationary and unit root regressors, so a single tuning parameter no longer over-penalizes one group relative to the other. However, as noted also in \citet[Remark 10]{MS2024}, the screening effect of Slasso, without further assumptions, does not guarantee selection consistency, namely \(
  P ( \hat{\mc{M}} = \mc{M}^{*}  ) \to 1 
\) as \(n \to \infty \), where \(\mc{M}^{*} = \{ j : \theta _{j} ^{*} \neq 0  \} \) collects the indices of the active regressors and \(\hat{\mc{M}}  = \{ j: \hat{\theta}  _{j} \neq 0  \} \) denotes the estimated active set.

Selection consistency is demanding even in the classical cross-sectional model with independent observations. There Plasso recovers the true active set only when the design satisfies the \textit{irrepresentable condition}, which caps the regression of the inactive regressors on the active ones, reinforced by a \textit{beta-min} condition that separates the nonzero coefficients from zero \citep{ZhaoYu2006, MeinshausenBuhlmann2006, BuhlmannvandeGeer2011}. 
These conditions are restrictive in cross-sections and grow untenable under persistence. They presume a Gram matrix with a fixed, well-conditioned limit, whereas Section~\ref{sec:consistency} shows that unit root regressors drive $n^{-1}\hat\Sigma$ to a \textit{random} functional of demeaned Brownian motion. The cross-correlations that the irrepresentable condition must bound are then random rather than fixed, and independent persistent regressors carry large spurious sample correlations \citep{Phillips1986}, so the incoherence that consistent selection presumes cannot be taken for granted. 

To achieve variable selection consistency and the oracle property, \citet{Zou2006} proposes the \emph{adaptive LASSO} (Alasso)
with data-driven penalty weights. Applied to model \eqref{eq:model}, it solves
\begin{equation}\label{eq:alasso}
  \hat\theta^A = \argmin_{\theta} \left\{
    \frac{1}{n}\|y - W\theta\|_2^2 + \lambda \sum_{j=1}^p \hat\tau_j |\theta_j|
  \right\},
\end{equation}
where $\hat\tau_j = |\hat\theta_j^{\mr{init}}|^{-\gamma}$ for some initial consistent estimator $\hat\theta^{\mr{init}}$, and $\gamma > 0$ is a tuning parameter.

In low dimensions, the OLS estimator $\hat\theta^{\mr{ols}}$ serves as the initial estimator and its rate of convergence, with mixed roots, is shown in \citet[Theorem 2]{LSG2022}. 
The weights \(\hat{\tau} _{j} \), constructed from \(\hat{\theta}^{\mr{ols}}_j\), separate the active regressors from the inactive ones, and adapt to the persistence level of the regressors. For \(\theta _{j} ^{*} \neq 0\), $\hat\theta_j^{\mr{ols}}$ converges to a nonzero limit, yielding a mild penalty weight $\hat\tau_j = \Op(1)$. Therefore, the penalty is negligible when $\sqrt{n}\lambda \to 0$ and does not distort the estimation of active coefficients. When \(\theta_{j} ^{*} = 0\), 
the OLS estimator attains the super-consistent rate \(\hat{\theta}_j^{\mr{ols}} = \Op\left( n^{-1} \right) \) for unit roots and the usual rate 
\(\hat{\theta}_j^{\mr{ols}} = \Op\left( n^{- 1 / 2}  \right)  \) for stationary regressors. Taking \(\gamma  = 1\), the weight \(\hat{\tau} _{j} \) in turn diverges at the rates \(n\) and \(\sqrt{n} \) for $I(1)$ and $I(0)$ regressors, respectively, which ensures sufficiently heavy penalties to force \(\hat{\theta}^{A}_j\) exactly to 0. \citet[Theorem~3]{LSG2022} formalize the intuition and establish the variable selection consistency for Alasso, given as 
$P(\hat{\mc{M}}^A = \mc{M}^*) \to 1$ as $n \to \infty$.

\subsection{Cointegration}
\label{sec:coint}


Up to now, we have considered a mixture of stationary and persistent regressors that are individually either stationary or (local) unit roots. In practice, a subset of the persistent regressors may be \textit{cointegrated}: individually $I(1)$, yet certain linear combinations are stationary. Cointegration introduces a third type of component into the regression and creates unique challenges for penalized estimation.

We cast a $p_c$-dimensional cointegration system $x_t^c$ in its triangular representation. Partition $x_t^c$ into a $p_{c,1} \times 1$ block $x_{1,t}^c$ and a $p_{c,2} \times 1$ block $x_{2,t}^c$, with $p_{c,1} + p_{c,2} = p_c$, and write
\begin{equation}\label{eq:coint}
\begin{aligned}
  x_{1,t}^c - A_1 x_{2,t}^c &= v_{1,t}, \\
  x_{2,t}^c - x_{2,t-1}^c &= v_{2,t},
\end{aligned}
\end{equation}
where $A_1$ is the $p_{c,1} \times p_{c,2}$ cointegrating matrix, $v_{1,t}$ is the stationary cointegrating residual, and $v_{2,t}$ is the stationary innovation to the $p_{c,2}$ common stochastic trends $x_{2,t}^c$. The rank $p_{c,1}$ counts the independent stationary combinations of the system, and $p_{c,2}$ counts its common $I(1)$ trends. 

The predictive content of a cointegration system resides in its stationary combination rather than in the individual $I(1)$ levels. In the predictive regression, accordingly, the cointegrating residual $v_{1,t-1}$ enters linearly via $\phi_1^*$, alongside the stationary regressors $Z_{t-1}$ and the non-cointegrating persistent regressors $X_{t-1}$,
\begin{equation}\label{eq:model_infeasible}
  y_t = \alpha^* + Z_{t-1}^\top \gamma^* + v_{1,t-1}^\top \phi_1^* + X_{t-1}^\top \beta^* + u_t,
\end{equation}
where the prediction error $u_t$ is uncorrelated with $Z_{t-1}$ and $v_{1,t-1}$, which identifies $\gamma^*$ and $\phi_1^*$ \citep[Eq.~(33)]{MS2024}. Regression \eqref{eq:model_infeasible} is \textit{infeasible}: the cointegrating matrix $A_1$ is unknown \textit{a priori}, so the residual $v_{1,t}$ is latent and cannot serve as a regressor.

Lacking $A_1$, the econometrician regresses on the observed levels instead. Substituting $v_{1,t-1} = x_{1,t-1}^c - A_1 x_{2,t-1}^c$ from \eqref{eq:coint} into the infeasible regression \eqref{eq:model_infeasible} yields the \textit{feasible} regression
\begin{equation}\label{eq:model_coint}
\begin{aligned}
  y_t &= \alpha^* + Z_{t-1}^\top \gamma^* + (x_{1,t-1}^c)^\top \phi_1^* + (x_{2,t-1}^c)^\top \phi_2^* + X_{t-1}^\top \beta^* + u_t \\
      &= \alpha^* + W_{t-1}^\top \theta^* + u_t,
\end{aligned}
\end{equation}
where the common-trend coefficient $\phi_2^* = -A_1^\top \phi_1^*$ is pinned down by the cointegration structure. Mapping into the baseline framework \eqref{eq:model}, $W_{t-1}$ stacks $Z_{t-1}$, the cointegrated levels $x_{1,t-1}^c$ and $x_{2,t-1}^c$ carrying the coefficient $\phi^* = (\phi_1^{*\top}, \phi_2^{*\top})^\top$, and $X_{t-1}$, for a total of $p = p_z + p_c + p_x$ regressors. 

Cointegration brings fundamental challenges to regularization in predictive regressions. Cointegrated regressors are individually nonstationary, yet they contribute to the regression jointly through a stationary linear combination. However, LASSO regularizes each coordinate separately with the penalty weight determined by the \textit{marginal} behavior of each regressor. Without the rotation invariance of OLS, LASSO cannot automatically adapt to the cointegration system.
\citet[Theorem~4]{MS2024} show that Slasso overly penalizes the active cointegrating component, and thus is inconsistent.


Cointegration also makes it difficult for Alasso to screen out the inactive cointegrating components, which breaks its variable selection consistency. The inconsistency stems again from the mismatch between the joint asymptotic behavior of the cointegrated system and the nonstationary marginal behavior of each cointegrated regressor.
The initial OLS estimator attains only the $1 / \sqrt{n} $ rate for the cointegrated regressors \citep[Theorem 2]{LSG2022}, so the adaptive weights are of the order \(\sqrt{n} \) rather than the $n$ rate required to screen out an isolated unit root regressor. This mismatch leads to only \textit{partial} variable selection consistency. 


Though Alasso does not completely resolve the variable selection issue for cointegrated regressors, its partial success points to a quick remedy. Given that the cointegration rank is consistently recovered, the over-selected inactive cointegrated regressors can be successfully eliminated by a second round of Alasso on the set of selected regressors. Motivated by this observation, \citet{LSG2022} propose the \textit{twin adaptive LASSO} (TAlasso), which applies Alasso twice. In the first round, Alasso is run as in \eqref{eq:alasso} to obtain the estimated active set $\hat{\mc{M}}^A = \{j : \hat\theta_j^A \neq 0\}$. In the second round, post-selection OLS is performed on $\hat{\mc{M}}^A$ to obtain refined estimates $\hat\theta_j^{\mr{po}}$, which serve as new penalty weights $\hat\tau_j^{\mr{po}} = |\hat\theta_j^{\mr{po}}|^{-\gamma}$. Formally, the TAlasso estimator is defined as
\begin{equation*}
  \hat\theta_{\hat{\mc{M}}^A}^{TA} = \argmin_{\theta} \left\{
   \frac{1}{n} \sum_{t=1}^n \bigg(y_t - \sum_{j \in \hat{\mc{M}}^A} w_{j,t-1} \theta_j \bigg)^2
    + \lambda \sum_{j \in \hat{\mc{M}}^A} \hat\tau_j^{\mr{po}} |\theta_j|
  \right\},
\end{equation*}
with $\hat\theta_j^{TA} = 0$ for $j \notin \hat{\mc{M}}^A$. \citet[Theorem 4]{LSG2022} show that  TAlasso achieves the 
oracle asymptotic distribution on the active set and
full variable selection consistency $\displaystyle P(\hat{\mc{M}}^{TA} = \mc{M}^*) \to 1$ as $n \to \infty$. TAlasso is the first estimator to achieve the oracle property in predictive regressions \textit{without} prior knowledge of the persistence levels of the regressors or the cointegrating relations among them. 

Both the Alasso and TAlasso results are established in the low-dimensional setting with fixed $p$. Variable selection in high-dimensional models with cointegration is an even more challenging question because a consistent initial estimator is unavailable when $p > n$. Recently, \citet{chen2026cointegrated} propose using folded concave penalties like the smoothly clipped absolute deviation (SCAD) \citep{FanLi2001} and the minimax concave penalty (MCP) \citep{Zhang2010} to address the difficulty of selecting cointegrated regressors, which goes beyond the scope of this paper. 

\subsection{Practical Guidelines and Software}
\label{sec:summary}

Several practical lessons emerge. For \textit{prediction} with many mixed-root predictors, Slasso is the recommended estimator, because it remains consistent across regressor types and is computationally efficient. For \textit{inference} on a few coefficients in a sparse high-dimensional predictive regression, XDlasso provides valid test statistics regardless of regressor persistence. For \textit{variable selection} in low-dimensional models, TAlasso restores the oracle property. 



The LASSO methods for predictive regressions can be implemented via the open-source \texttt{R} package \texttt{LasForecast}, which we use for the empirical analysis in this paper. Built on \texttt{glmnet}, the package offers a unified user interface to the LASSO estimators and automates the main tasks in predictive-regression practice: tuning for time series data, backtesting, and inference. The package, together with its documentation, is publicly available at \url{https://github.com/zhan-gao/LasForecast}.

\section{Return Prediction in the Chinese Stock Market}
\label{sec:empirical}
\label{sec:data}
\label{sec:predictability}

This section applies the methods in Section~\ref{sec:theory} to monthly Chinese equity-market data. We forecast the one-month-ahead return on the SSE Composite Index using macroeconomic predictors and aggregated variables constructed from the cross-section of firm characteristics. We examine the out-of-sample prediction performance, variable selection, and high-dimensional inference in turn.

\subsection{Empirical Design}
\label{sec:empirical-design}

Our forecasting target is the monthly return on the SSE Composite Index, a capitalization-weighted price index of the broad market, which serves as a Chinese counterpart to the U.S.\ market return studied in \citet{WelchGoyal2008}. Let $y_{t+1}$ denote the SSE Composite return in month $t+1$ and let $W_t$ collect the predictors observed in month $t$. We consider the predictive regression in \eqref{eq:model}.

At each forecast origin $t$, we re-estimate the intercept and slope coefficients over a rolling 120-month window ending at $t$ and form the one-month-ahead forecast
\begin{equation*}
\widehat y_{t+1\mid t} = \widehat\alpha_t + W_t^\top\widehat\theta_t.
\end{equation*}
We use two predictor sets for $W_t$. The low-dimensional design contains eleven macroeconomic series and parallels the specification of \citet{WelchGoyal2008}. In this design, we compare Plasso, Slasso, Alasso, and TAlasso with unrestricted OLS, the prevailing-mean benchmark, that is, a random walk with drift (RWwD), and the ridge counterparts of Plasso and Slasso, denoted PRidge and SRidge. The high-dimensional design contains 264 monthly predictors aggregated from the cross-sectional distribution of firm characteristics, exceeding the rolling estimation window of 120 observations.

Within each estimation window, we select the tuning parameters of all LASSO and ridge estimators by ten-fold blocked cross-validation with contiguous time blocks. We summarize the forecast errors $y_{t+1}-\widehat y_{t+1\mid t}$ by the mean squared forecast error (MSE) and by the out-of-sample $R^2$, denoted $R^2_{\mr{oos}}$ \citep{CampbellThompson2008}, relative to RWwD. Results are reported for the full evaluation period and for two subsamples, before 2020 (pre-COVID) and from January 2020 onward (post-COVID). We also report variable-selection frequencies in the low-dimensional design and XDlasso tests on representative firm characteristics in the high-dimensional design.

\subsection{Macroeconomic and Firm-Level Predictors}
\label{sec:data-index}
\label{sec:data-stock}
\label{sec:data-agg}
\label{sec:agg-persistence}

Following \citet{LeippoldWangZhou2021}, we acquire data for the prediction exercise from the Wind database, the China Stock Market and Accounting Research (CSMAR) database, and the National Bureau of Statistics. The data cover all A-share stocks listed on the Shanghai and Shenzhen exchanges. The resulting predictors fall into two broad categories, macroeconomic predictors and firm-level predictors, which we describe below.

\subsubsection{Macroeconomic Predictors}

The macroeconomic predictor set comprises eleven variables over a complete-case sample of 288 months from January 2002 through December 2025. Eight mirror \citet{WelchGoyal2008}: the dividend-price ratio (\texttt{dp}), dividend-payout ratio (\texttt{de}), earnings-price ratio (\texttt{ep}), book-to-market ratio (\texttt{bm}), net equity expansion (\texttt{ntis}), stock variance (\texttt{svar}), term spread (\texttt{tms}), and inflation (\texttt{infl}). Three additional series capture features specific to the Chinese economy and equity market: monthly turnover (\texttt{mtr}), M2 growth (\texttt{m2gr}), and international-trade-volume growth (\texttt{itgr}).

The persistence level of predictors governs the asymptotic behavior of the estimators in Section \ref{sec:theory}. Table~\ref{tab:adf} therefore reports the AR(1) coefficient and the $p$-value of the augmented Dickey--Fuller (ADF) unit-root test for the target return and each macroeconomic predictor. 

\begin{table}[htbp]
\centering
\caption{Persistence Diagnostics for the Macroeconomic Series. \label{tab:adf}}
\vspace{-0.5cm}
\begin{center}
\begin{tabular*}{0.90\textwidth}{@{\extracolsep{\fill}}llrr@{}}
\toprule
Variable & Symbol & AR(1) & ADF $p$-value \\
\midrule
SSE Composite return                 & \texttt{y}    & $0.105$ & $<\!0.001$ \\
Dividend-price ratio                 & \texttt{dp}   & $0.970$ & $0.022$ \\
Dividend-payout ratio                & \texttt{de}   & $0.970$ & $0.016$ \\
Earnings-price ratio                 & \texttt{ep}   & $0.963$ & $0.009$ \\
Book-to-market ratio                 & \texttt{bm}   & $0.980$ & $0.369$ \\
Net equity expansion                 & \texttt{ntis} & $0.863$ & $0.036$ \\
Stock variance                       & \texttt{svar} & $0.659$ & $0.006$ \\
Term spread                          & \texttt{tms}  & $0.876$ & $0.112$ \\
Inflation                            & \texttt{infl} & $0.952$ & $0.037$ \\
Monthly turnover                     & \texttt{mtr}  & $0.804$ & $0.048$ \\
M2 growth                            & \texttt{m2gr} & $0.981$ & $0.695$ \\
International-trade-volume growth     & \texttt{itgr} & $0.888$ & $0.027$ \\
\bottomrule
\end{tabular*}
\end{center}
\par\parbox{0.95\textwidth}{\footnotesize \textit{Notes:} This table reports persistence diagnostics for the SSE Composite return and the eleven macroeconomic predictors over January 2002--December 2025 ($288$ monthly observations). AR(1) is the OLS estimate of $\rho$ in $x_t=c+\rho x_{t-1}+e_t$. The ADF $p$-value comes from an augmented Dickey--Fuller regression with an intercept and a lag length of at most 12 selected by the Akaike information criterion.}
\end{table}

\begin{figure}[htbp]
\centering
\caption{Time Series of the Macroeconomic Variables. \label{fig:index-ts}}
\vspace{-0.3cm}
\includegraphics[width=0.95\textwidth,height=0.76\textheight,keepaspectratio]{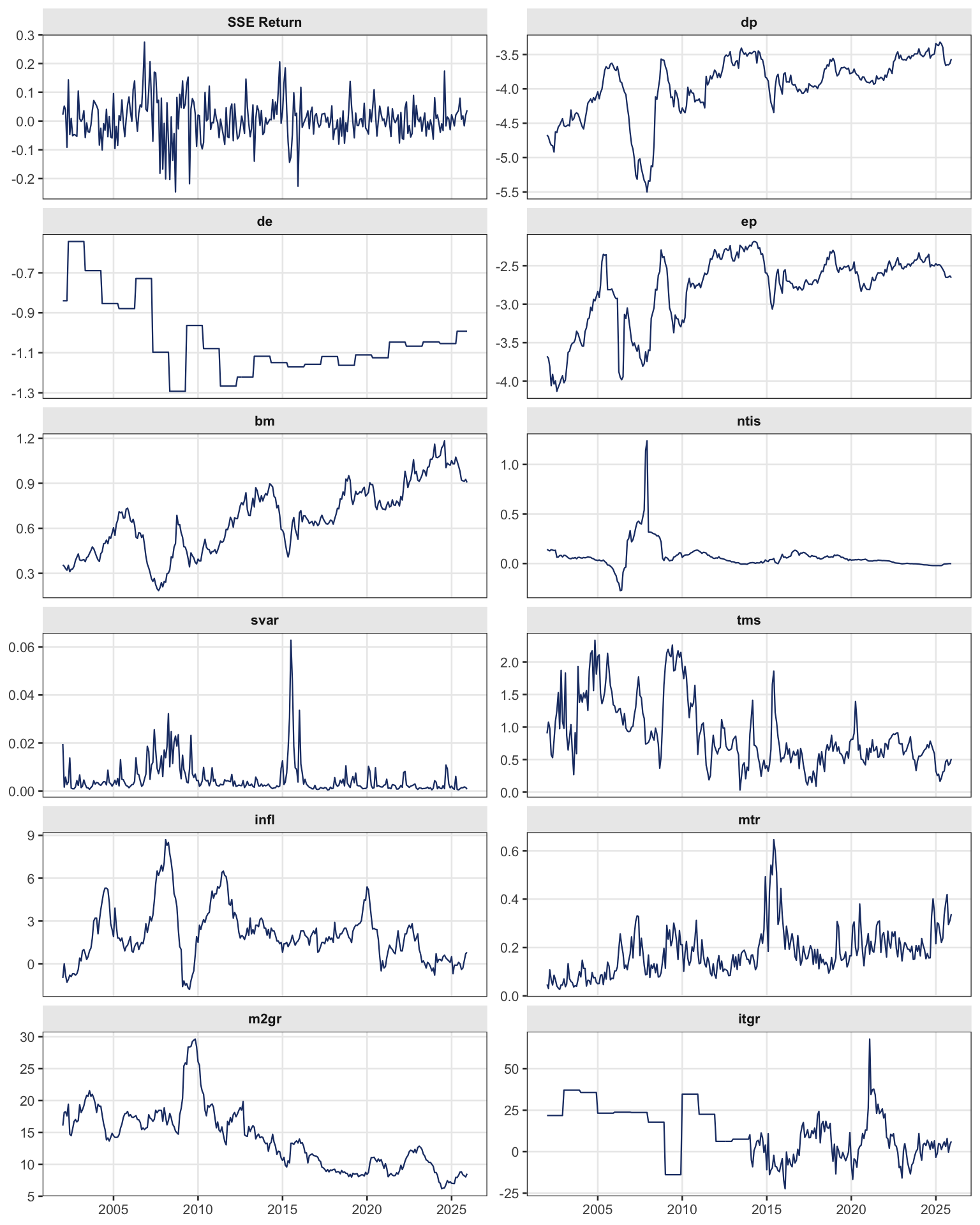}
\par\parbox{0.95\textwidth}{\footnotesize \textit{Notes:} This figure displays the monthly SSE Composite return ($y_t$) and the eleven macroeconomic predictors from January 2002 through December 2025. Each panel uses its own vertical scale.}
\end{figure}

As shown in Table \ref{tab:adf}, the predictors display strong and heterogeneous persistence, whereas the SSE return is stationary. The AR(1) coefficients of the predictors range from $0.659$ for \texttt{svar} to $0.981$ for \texttt{m2gr}. The ADF test does not reject a unit root for \texttt{bm}, \texttt{tms}, and \texttt{m2gr}. It rejects at the $5\%$ level for the other eight predictors, although the AR(1) coefficients of \texttt{dp}, \texttt{de}, \texttt{ep}, and \texttt{infl} exceed $0.95$. 
Figure~\ref{fig:index-ts} visualizes the heterogeneity in persistence levels. For example, the valuation ratios are highly persistent, with pronounced comovement between \texttt{dp} and \texttt{ep}, whereas \texttt{svar} and \texttt{mtr} exhibit substantial short-run variation. These findings echo the mixed-root environment in \eqref{eq:model_coint}.

\subsubsection{Firm-Level Predictors}

Our firm-level predictors build on the 94 firm characteristics of \citet{LeippoldWangZhou2021}. The panel contains about 764{,}000 stock-month observations across 5{,}374 firms from January 1999 through January 2026. The number of stocks increases from roughly 780 to over 5,100 as the market grows. The characteristics span firm fundamentals, momentum, liquidity, risk, and features specific to the Chinese equity market. Table~\ref{tab:char-categories} reports an overview of seven categories of the characteristics with variable counts and representative members.

\begin{table}[tbp]
\centering
\caption{Firm-Level Characteristics by Category. \label{tab:char-categories}}
\vspace{-0.5cm}
\begin{center}
\begin{tabular}{p{0.19\textwidth} c p{0.67\textwidth}}
\toprule
Category & Count & Representative members \\
\midrule
Value & 8 & Book-to-market (\texttt{bm}), dividend yield (\texttt{dy}), sales-to-price (\texttt{sp}), cash-flow-to-price (\texttt{cfp}) \\
Momentum & 8 & 1-month (\texttt{mom1m}), 6-month (\texttt{mom6m}), 12-month (\texttt{mom12m}), change in momentum (\texttt{chmom}) \\
Profitability & 15 & Return on equity (\texttt{roeq}), operating profitability (\texttt{operprof}), gross profitability (\texttt{gma}), return on assets (\texttt{roaq}) \\
Investment and Intangibles & 38 & Asset growth (\texttt{agr}), accruals (\texttt{acc}), net share issuance (\texttt{chcsho}), R\&D-to-market (\texttt{rd\_mve}), real estate (\texttt{realestate}), industry concentration (\texttt{herf}) \\
Liquidity & 9 & Share turnover (\texttt{turn}), dollar trading volume (\texttt{dolvol}), illiquidity (\texttt{ill}), size (\texttt{mve}) \\
Risk & 8 & Market beta (\texttt{beta}), idiosyncratic volatility (\texttt{idiovol}), return volatility (\texttt{volatility}), maximum daily return (\texttt{maxret}) \\
China-specific & 8 & Abnormal turnover (\texttt{atr}) \citep{PanTangYuXu2016}, trend factor (\texttt{er\_trend}) \citep{LiuZhouZhu2020}, ownership concentration (\texttt{top10holderrate}), ownership dummies (\texttt{soe}, \texttt{private}) \\
\bottomrule
\end{tabular}
\end{center}
\par\parbox{0.95\textwidth}{\footnotesize \textit{Notes:} This table classifies the 94 firm characteristics of \citet{LeippoldWangZhou2021} into categories that broadly follow \citet{HouXueZhang2015}.}
\end{table}

Following \citet{EngelbergMcLeanPontiffRinggenberg2023} and \citet{HirshleiferHouTeoh2009}, we convert the firm-level panel into monthly predictors by aggregating each characteristic across stocks. Let $x_{i,t}^{(k)}$ denote characteristic $k$ for stock $i$ in month $t$ and $N_t$ the number of stocks with an observation for that characteristic. We compute three cross-sectional summaries.
 The first is the value-weighted mean
\begin{equation*}
  \bar x_t^{vw,k} = \sum_{i=1}^{N_t} w_{i,t}\, x_{i,t}^{(k)}, 
\end{equation*}
where $w_{i,t}  = \frac{\mr{mve}_{i,t}}{\sum_{j=1}^{N_t}\mr{mve}_{j,t}}$ is stock $i$'s share of total market capitalization. This mean measures the characteristic exposure of the value-weighted market portfolio. The second is the cross-sectional dispersion
\begin{equation*}
  \sigma_t^{k} = \bigg[ N_t^{-1} \sum_{i=1}^{N_t} \big(x_{i,t}^{(k)} - \bar x_t^{ew,k}\big)^2 \bigg]^{1/2},
\end{equation*}
where $\bar x_t^{ew,k}=N_t^{-1}\sum_{i=1}^{N_t} x_{i,t}^{(k)}$ is the equal-weighted mean. Dispersion captures firm-level heterogeneity in characteristic $k$. The third is the long--short decile spread
\begin{equation*}
  \Delta_t^{k} = \bar x_t^{\mr{top},k} - \bar x_t^{\mr{bot},k},
\end{equation*}
the difference between the equal-weighted means of the characteristic in its top and bottom deciles. The spread measures the separation of the two tails, in analogy to high-minus-low portfolio sorts \citep{FamaFrench1993}. Each aggregate is computed whenever $N_t \ge 30$.

We exclude five of the 94 characteristics. The earnings-announcement return (\texttt{ear}) is the only characteristic with more than $30\%$ missing values. The four mutually exclusive ownership indicators (\texttt{soe}, \texttt{private}, \texttt{foreign}, and \texttt{others}) have aggregates that are nearly time-invariant and collinear. The three remaining binary indicators (\texttt{divi}, \texttt{divo}, and \texttt{rd}) enter only the value-weighted panel, each as the capitalization-weighted share of firms carrying the indicator. Their binary support renders dispersion redundant and decile spreads degenerate. Following \citet{GreenHandZhang2017}, we winsorize each continuous characteristic monthly at the 1st and 99th percentiles before aggregation.\footnote{Before winsorization, we clean a small set of series with identifiable raw-data artifacts. Values beyond variable-specific cutoffs are set to missing for \texttt{pchcapx\_ia}, \texttt{grCAPX}, \texttt{sgr}, \texttt{pctacc}, \texttt{pchdepr}, \texttt{chtx}, and \texttt{chempia}. Amihud illiquidity (\texttt{ill}) is log-transformed, and each stock's first trading month is excluded when constructing \texttt{maxret} and \texttt{volatility}. The industry-adjusted profit-margin change (\texttt{chpm\_ia}) is reconstructed by demeaning the winsorized raw change within industry.}

Together with the realized monthly stock return, the 86 retained continuous characteristics yield 87 series under each aggregation. Adding the three binary indicators to the value-weighted panel gives 90 value-weighted, 87 dispersion, and 87 long--short series, or 264 predictors in total. Missing aggregate values arise only early in the sample, when fewer than 30 firms have an observation for a characteristic. Trimming to the common balanced window leaves 253 monthly observations, from December 2004 through December 2025.

\begin{figure}[htbp]
\centering
\caption{Persistence Diagnostics for the Aggregate Predictors. \label{fig:agg-persistence}}
\vspace{-0.3cm}
\includegraphics[width=0.95\textwidth]{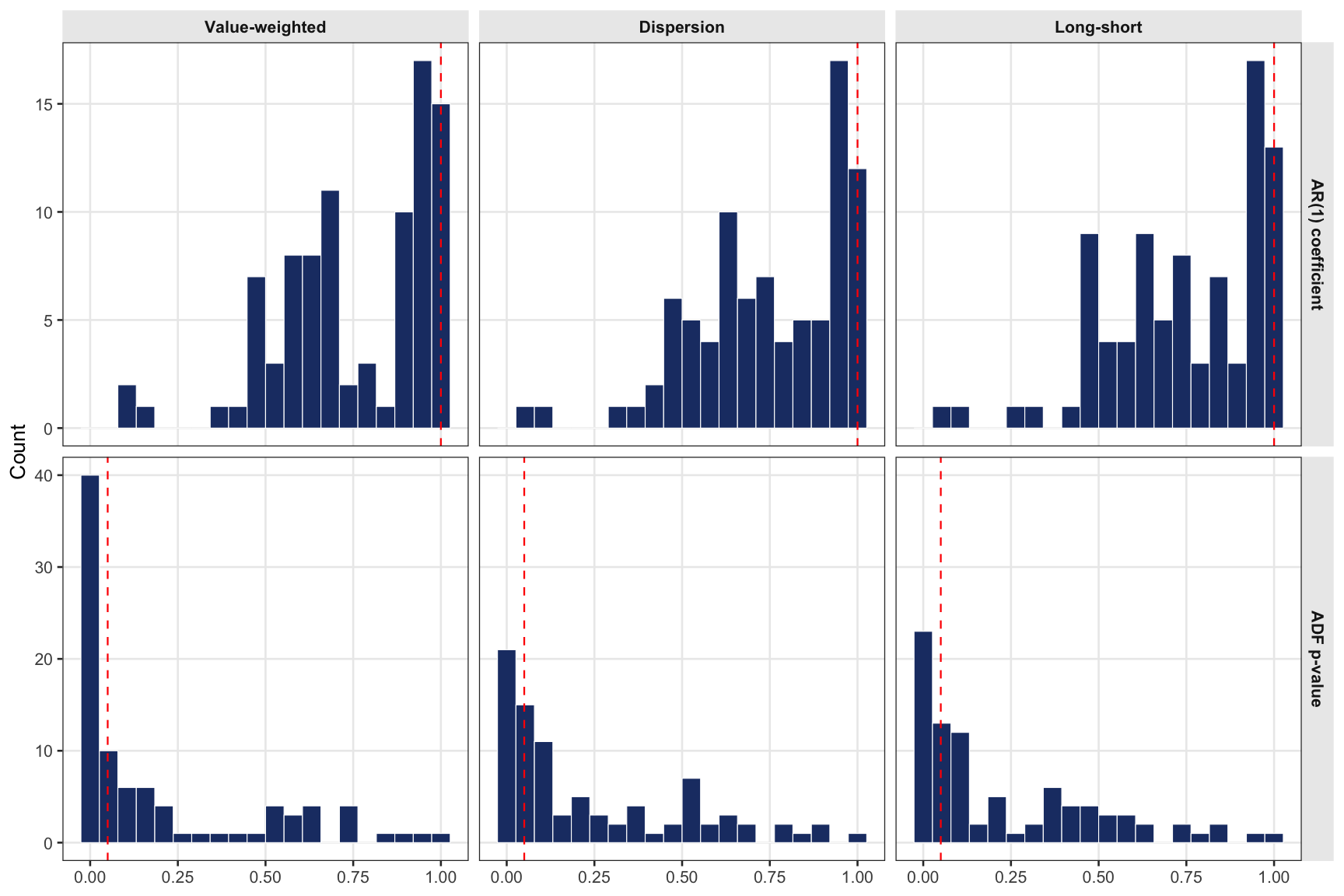}
\par\parbox{0.95\textwidth}{\footnotesize \textit{Notes:} This figure reports persistence diagnostics for the 264 aggregate predictors over the balanced sample, December 2004--December 2025 (253 months). For each aggregation, the top row plots the distribution of AR(1) coefficients and the bottom row that of ADF $p$-values, both computed as in Table~\ref{tab:adf}. Dashed vertical lines mark $\text{AR}(1)=1$ and $p=0.05$.}
\end{figure}

The 264 aggregate predictors span a wide range of persistence (Figure~\ref{fig:agg-persistence}), which supports the mixed-root model setup. Within each panel, the AR(1) coefficients run from near zero to near unity, with medians of $0.79$, $0.76$, and $0.76$ for the value-weighted, dispersion, and long--short panels, respectively. At the $5\%$ level, the ADF test fails to reject the unit-root null for $47.8\%$ of value-weighted, $66.7\%$ of dispersion, and $67.8\%$ of long--short predictors.

\subsection{Out-of-Sample Prediction Performance}

\subsubsection{Low-Dimensional Setting}
\label{sec:goal1}

With the eleven macroeconomic predictors, our rolling-window forecast scheme delivers 168 forecasts, from January 2012 through December 2025. Table~\ref{tab:goal1-metrics} reports their MSE and $R^2_{\mr{oos}}$. Over the full evaluation period, Slasso is the only estimator that beats the prevailing mean, with $R^2_{\mr{oos}} = 0.71\%$, and it also leads before 2020. In monthly return prediction, gains of this magnitude are economically meaningful for a mean--variance investor \citep{CampbellThompson2008}. For comparison, \citet{GuKellyXiu2020} report monthly out-of-sample $R^2$ values between $0.71\%$ and $1.80\%$ for bottom-up S\&P~500 forecasts from nonlinear models, and $0.33\%$--$0.40\%$ for stock-level forecasts.

\begin{table}[htbp]
\centering
\caption{Out-of-Sample Forecast Accuracy: Macroeconomic Predictors. \label{tab:goal1-metrics}}
\vspace{-0.2cm}
\begin{tabular*}{0.95\textwidth}{@{\extracolsep{\fill}}lrrrrrr@{}}
  \toprule
  & \multicolumn{2}{c}{Full Sample} & \multicolumn{2}{c}{Pre-COVID} & \multicolumn{2}{c}{Post-COVID} \\
 \cmidrule(lr){2-3}\cmidrule(lr){4-5}\cmidrule(lr){6-7}
 Method & MSE & $R^2_{\mr{oos}}$ & MSE & $R^2_{\mr{oos}}$ & MSE & $R^2_{\mr{oos}}$ \\
 \midrule
 OLS     & $4.086$ & $-29.80$ & $4.740$ & $-16.16$ & $3.213$ & $-68.79$ \\
 Plasso  & $3.404$ & $-8.15$ & $4.399$ & $-7.79$ & $2.078$ & $-9.15$ \\
 Slasso  & $3.126$ & $0.71$ & $4.008$ & $1.80$ & $1.949$ & $-2.40$ \\
 PRidge  & $3.340$ & $-6.11$ & $4.352$ & $-6.65$ & $1.991$ & $-4.58$ \\
 SRidge  & $3.226$ & $-2.48$ & $4.203$ & $-2.98$ & $1.924$ & $-1.07$ \\
 Alasso  & $3.430$ & $-8.95$ & $4.360$ & $-6.84$ & $2.189$ & $-14.98$ \\
 TAlasso & $3.549$ & $-12.76$ & $4.374$ & $-7.18$ & $2.450$ & $-28.71$ \\
\bottomrule
\end{tabular*}
\par\vspace{0.15cm}
\parbox{0.95\textwidth}{\footnotesize \textit{Notes:} This table reports one-month-ahead forecast accuracy for the SSE Composite return using 120-month rolling windows and ten-fold blocked cross-validation. MSE is in units of $10^{-3}$. For evaluation period $\mathcal T$, $R^2_{\mr{oos}}=1-\sum_{t\in\mathcal T}(y_{t+1}-\widehat y_{t+1\mid t})^2/\sum_{t\in\mathcal T}(y_{t+1}-\bar y_{t+1\mid t})^2$ \citep{CampbellThompson2008}, in percent, where $\bar y_{t+1\mid t}$ is the prevailing-mean forecast (RWwD). Full Sample spans January 2012--December 2025 ($168$ months), Pre-COVID spans January 2012--December 2019 ($96$ months), and Post-COVID spans January 2020--December 2025 ($72$ months).}
\end{table}

Standardization improves forecast accuracy within both the LASSO pair and the ridge pair in every period, although every estimator other than Slasso has a negative $R^2_{\mr{oos}}$ throughout. From January 2020 onward, no forecast from the macroeconomic predictors beats the prevailing mean, and the gap between methods widens. Slasso and SRidge stay close to the benchmark, whereas the $R^2_{\mr{oos}}$ of unrestricted OLS falls to $-68.79\%$.

\begin{figure}[htbp]
\centering
\caption{Variable Selection Frequencies in the Low-Dimensional Design. \label{fig:goal1-freq-all}}
\vspace{-0.1cm}
\includegraphics[width=0.55\textwidth]{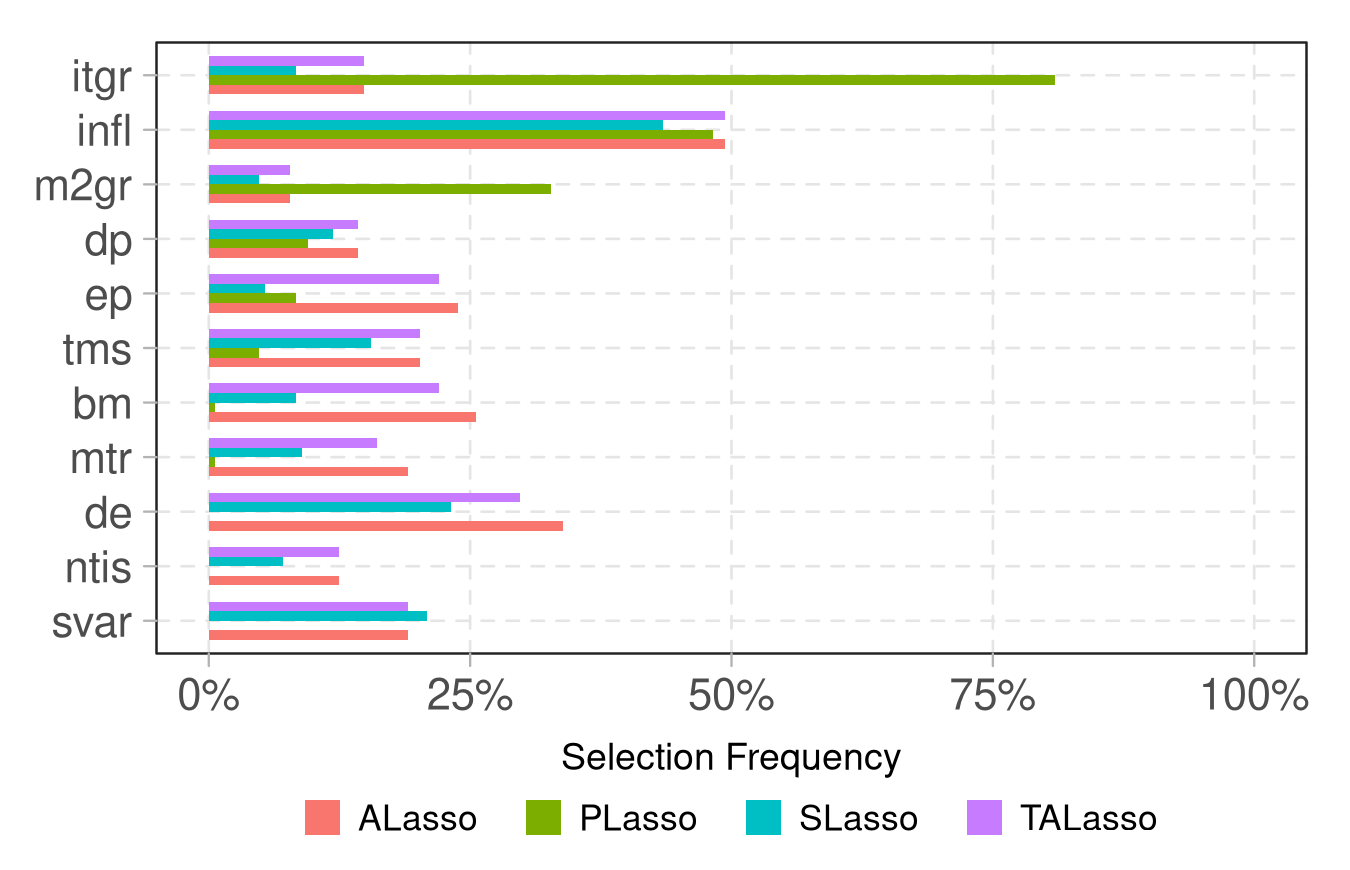}
\par\vspace{0.1cm}
\parbox{0.95\textwidth}{\footnotesize \textit{Notes:} This figure plots the fraction of the 168 rolling 120-month estimation windows (forecast months January 2012--December 2025) in which each macroeconomic predictor receives a nonzero coefficient under Plasso, Slasso, Alasso, and TAlasso.}
\end{figure}

Figure~\ref{fig:goal1-freq-all} shows that the four LASSO estimators select different sets of predictors.
Plasso concentrates on the three predictors with the largest sample standard deviations. These are international-trade-volume growth (\texttt{itgr}), M2 growth (\texttt{m2gr}), and inflation (\texttt{infl}), with standard deviations of $15.4$, $4.9$, and $1.9$, compared with at most $0.5$ for the valuation ratios. This reflects the scale dependence described in Section~\ref{sec:estimators}. 
On the other hand, Slasso is invariant to the unit of measure and selects more broadly. Its most frequently selected predictors are \texttt{infl}, the dividend-payout ratio (\texttt{de}), stock variance (\texttt{svar}), and the term spread (\texttt{tms}). Alasso and TAlasso similarly diversify across predictors, with higher overall selection frequencies than Slasso.

\subsubsection{High-Dimensional Setting}
\label{sec:goal2}

The high-dimensional exercise stacks the value-weighted, dispersion, and long--short panels into 264 predictors. Because each estimation window has 120 observations, unrestricted OLS is infeasible. Table~\ref{tab:goal2-metrics} compares the sparse Plasso and Slasso forecasts with the dense PRidge and SRidge forecasts, again relative to the prevailing mean. The balanced sample yields 133 forecasts, from December 2014 through December 2025.

\begin{table}[htbp]
\centering
\caption{Out-of-Sample Forecast Accuracy: 264 Aggregate Predictors. \label{tab:goal2-metrics}}
\vspace{-0.2cm}
  \begin{tabular*}{0.95\textwidth}{@{\extracolsep{\fill}}lrrrrrr@{}}
    \toprule
     & \multicolumn{2}{c}{Full Sample} & \multicolumn{2}{c}{Pre-COVID} & \multicolumn{2}{c}{Post-COVID} \\
    \cmidrule(lr){2-3}\cmidrule(lr){4-5}\cmidrule(lr){6-7}
    Method & MSE & $R^2_{\mr{oos}}$ & MSE & $R^2_{\mr{oos}}$ & MSE & $R^2_{\mr{oos}}$ \\
    \midrule
    Plasso  & $3.451$ & $-8.00$ & $4.971$ & $-5.29$ & $2.164$ & $-13.68$ \\
    Slasso  & $3.190$ & $0.17$ & $4.753$ & $-0.68$ & $1.867$ & $1.94$ \\
    PRidge  & $3.959$ & $-23.89$ & $5.448$ & $-15.41$ & $2.698$ & $-41.71$ \\
    SRidge  & $3.091$ & $3.27$ & $4.468$ & $5.35$ & $1.924$ & $-1.09$ \\
    \bottomrule
    \end{tabular*}
\par\vspace{0.15cm}
\par\parbox{0.95\textwidth}{\footnotesize \textit{Notes:} This table reports one-month-ahead forecast accuracy for the SSE Composite return based on 264 aggregate firm-characteristic predictors (December 2004--December 2025) and 120-month rolling estimation windows with ten-fold blocked cross-validation. MSE is in units of $10^{-3}$, and $R^2_{\mr{oos}}$ is in percent relative to the prevailing-mean forecast. Full Sample spans December 2014--December 2025 ($133$ months), Pre-COVID spans December 2014--December 2019 ($61$ months), and Post-COVID spans January 2020--December 2025 ($72$ months).}
\end{table}

Standardization is decisive for both sparse and dense shrinkage in high dimensions. Over the full evaluation period, Slasso attains $R^2_{\mr{oos}}=0.17\%$ against $-8.00\%$ for Plasso. The gain within the ridge pair is even larger.
Between the two standardized estimators, SRidge leads before 2020, with $R^2_{\mr{oos}}=5.35\%$ against $-0.68\%$ for Slasso, which is consistent with a predictive signal that is spread across many firm characteristics in those years. From January 2020 onward, the ranking reverses: Slasso attains $1.94\%$, which is the only positive value in the post-COVID period across both designs.
Across the six combinations of predictor set and evaluation period in Tables~\ref{tab:goal1-metrics} and \ref{tab:goal2-metrics}, either Slasso or SRidge leads the out-of-sample performance.

\subsection{High-Dimensional Inference}
\label{sec:goal3}

In addition to the out-of-sample forecast accuracy, practitioners are also interested in testing which characteristics drive return predictability.
We apply the XDlasso procedure of Section~\ref{sec:inference} to one representative characteristic from each of the seven categories in Table~\ref{tab:char-categories} to examine their predictive significance. 
Table~\ref{tab:goal3-comb} reports the XDlasso coefficients and heteroskedasticity-robust $t$-statistics of the value-weighted, dispersion, and long--short representations for each characteristic. It also reports the Wald statistic for the joint null that the three coefficients are zero. 

\begin{table}[htb]
\centering
\caption{XDlasso Inference in the 264-Predictor Design. \label{tab:goal3-comb}}
\vspace{-0.2cm}
\footnotesize
\setlength{\tabcolsep}{0pt}
\renewcommand{\arraystretch}{1.05}
\begin{tabular*}{\textwidth}{@{\extracolsep{\fill}}llcccccccccccc@{}}
\toprule
 &  & \multicolumn{4}{c}{Full Sample} & \multicolumn{4}{c}{Dec.\ 2004 to Dec.\ 2014} & \multicolumn{4}{c}{Jan.\ 2015 to Dec.\ 2025} \\
\cmidrule(lr){3-6}\cmidrule(lr){7-10}\cmidrule(lr){11-14}
Category & Var. & VW & Disp & LS & Wald & VW & Disp & LS & Wald & VW & Disp & LS & Wald \\
\midrule
Value & \texttt{dy} & $0.01^{**}$ & $0.03^{***}$ & $0.01^{***}$ & \multirow{2}{*}{$8.67^{**}$} & $0.01^{**}$ & $0.02^{**}$ & $0.01^{**}$ & \multirow{2}{*}{$9.95^{**}$} & $0.01^{*}$ & $0.02^{*}$ & $0.01^{*}$ & \multirow{2}{*}{$3.83$} \\
 &  & {\scriptsize $\mathit{(2.53)}$} & {\scriptsize $\mathit{(2.64)}$} & {\scriptsize $\mathit{(2.60)}$} &  & {\scriptsize $\mathit{(2.18)}$} & {\scriptsize $\mathit{(2.35)}$} & {\scriptsize $\mathit{(2.32)}$} &  & {\scriptsize $\mathit{(1.79)}$} & {\scriptsize $\mathit{(1.95)}$} & {\scriptsize $\mathit{(1.95)}$} &  \\
\addlinespace[3pt]
Momentum & \texttt{mom6m} & $-0.09$ & $-0.14$ & $-0.02$ & \multirow{2}{*}{$1.91$} & $-0.11$ & $-3.91$ & $-0.26$ & \multirow{2}{*}{$4.25$} & $-0.10$ & $0.27$ & $-0.22$ & \multirow{2}{*}{$6.56^{*}$} \\
 &  & {\scriptsize $\mathit{(-1.13)}$} & {\scriptsize $\mathit{(-0.24)}$} & {\scriptsize $\mathit{(-0.14)}$} &  & {\scriptsize $\mathit{(-0.91)}$} & {\scriptsize $\mathit{(-1.10)}$} & {\scriptsize $\mathit{(-0.54)}$} &  & {\scriptsize $\mathit{(-1.51)}$} & {\scriptsize $\mathit{(0.56)}$} & {\scriptsize $\mathit{(-0.29)}$} &  \\
\addlinespace[3pt]
Profitability & \texttt{gma} & $-2.19$ & $-2.48$ & $-0.58$ & \multirow{2}{*}{$1.79$} & $-1.51^{*}$ & $-4.45^{*}$ & $-0.60$ & \multirow{2}{*}{$3.42$} & $-0.20$ & $-0.35$ & $-0.11$ & \multirow{2}{*}{$1.01$} \\
 &  & {\scriptsize $\mathit{(-1.09)}$} & {\scriptsize $\mathit{(-1.27)}$} & {\scriptsize $\mathit{(-1.22)}$} &  & {\scriptsize $\mathit{(-1.68)}$} & {\scriptsize $\mathit{(-1.68)}$} & {\scriptsize $\mathit{(-1.48)}$} &  & {\scriptsize $\mathit{(-0.34)}$} & {\scriptsize $\mathit{(-0.29)}$} & {\scriptsize $\mathit{(-0.32)}$} &  \\
\addlinespace[3pt]
Inv.\ \& Int. & \texttt{rd\_mve} & $-8.62^{**}$ & $-12.10$ & $-5.01$ & \multirow{2}{*}{$5.72$} & $-44.80$ & $-12.37$ & $-7.17^{*}$ & \multirow{2}{*}{$5.16$} & $-5.69$ & $-2.30$ & $-0.60$ & \multirow{2}{*}{$0.61$} \\
 &  & {\scriptsize $\mathit{(-2.08)}$} & {\scriptsize $\mathit{(-1.36)}$} & {\scriptsize $\mathit{(-1.60)}$} &  & {\scriptsize $\mathit{(-1.59)}$} & {\scriptsize $\mathit{(-1.37)}$} & {\scriptsize $\mathit{(-1.72)}$} &  & {\scriptsize $\mathit{(-0.52)}$} & {\scriptsize $\mathit{(-0.25)}$} & {\scriptsize $\mathit{(-0.18)}$} &  \\
\addlinespace[3pt]
Liquidity & \texttt{turn} & $0.24$ & $0.01$ & $0.00$ & \multirow{2}{*}{$2.29$} & $0.55^{*}$ & $0.61$ & $0.06$ & \multirow{2}{*}{$4.67$} & $-0.24$ & $0.69$ & $0.18$ & \multirow{2}{*}{$6.29^{*}$} \\
 &  & {\scriptsize $\mathit{(1.37)}$} & {\scriptsize $\mathit{(0.05)}$} & {\scriptsize $\mathit{(0.01)}$} &  & {\scriptsize $\mathit{(1.79)}$} & {\scriptsize $\mathit{(0.68)}$} & {\scriptsize $\mathit{(0.33)}$} &  & {\scriptsize $\mathit{(-1.27)}$} & {\scriptsize $\mathit{(1.46)}$} & {\scriptsize $\mathit{(1.57)}$} &  \\
\addlinespace[3pt]
Risk & \texttt{beta} & $-2.68$ & $0.01$ & $-0.01$ & \multirow{2}{*}{$3.40$} & $-1.68$ & $-0.96$ & $-0.29$ & \multirow{2}{*}{$4.02$} & $-1.66$ & $0.26$ & $0.05$ & \multirow{2}{*}{$6.52^{*}$} \\
 &  & {\scriptsize $\mathit{(-1.39)}$} & {\scriptsize $\mathit{(0.03)}$} & {\scriptsize $\mathit{(-0.12)}$} &  & {\scriptsize $\mathit{(-1.63)}$} & {\scriptsize $\mathit{(-0.83)}$} & {\scriptsize $\mathit{(-0.76)}$} &  & {\scriptsize $\mathit{(-1.46)}$} & {\scriptsize $\mathit{(0.80)}$} & {\scriptsize $\mathit{(0.59)}$} &  \\
\addlinespace[3pt]
China & \texttt{top10hld} & $-0.00$ & $-0.07$ & $-0.01^{*}$ & \multirow{2}{*}{$4.11$} & $0.01$ & $-0.10$ & $-0.01$ & \multirow{2}{*}{$1.45$} & $0.02$ & $-1.90^{**}$ & $-0.01$ & \multirow{2}{*}{$7.10^{*}$} \\
 &  & {\scriptsize $\mathit{(-0.31)}$} & {\scriptsize $\mathit{(-1.26)}$} & {\scriptsize $\mathit{(-1.75)}$} &  & {\scriptsize $\mathit{(0.28)}$} & {\scriptsize $\mathit{(-0.89)}$} & {\scriptsize $\mathit{(-0.38)}$} &  & {\scriptsize $\mathit{(0.65)}$} & {\scriptsize $\mathit{(-2.06)}$} & {\scriptsize $\mathit{(-1.05)}$} &  \\
\bottomrule
\end{tabular*}
\par\vspace{0.15cm}
\parbox{\textwidth}{\footnotesize \textit{Notes:} This table reports XDlasso inference for one representative characteristic per category in the 264-predictor design: dividend yield (\texttt{dy}), six-month momentum (\texttt{mom6m}) \citep{JegadeeshTitman1993}, gross profitability (\texttt{gma}) \citep{NovyMarx2013}, R\&D-to-market (\texttt{rd\_mve}), share turnover (\texttt{turn}), market beta (\texttt{beta}), and top-ten ownership concentration (\texttt{top10hld}, abbreviating \texttt{top10holderrate}). Each characteristic enters through its value-weighted (VW), cross-sectional-dispersion (Disp), and long--short (LS) representations, and each test conditions on all remaining predictors. Entries are debiased coefficients, with heteroskedasticity-robust $t$-statistics \citep[Appendix~B.3]{GLMS2026} in parentheses. Wald is the statistic for the joint null that the VW, Disp, and LS coefficients are zero, with three degrees of freedom. Auxiliary LASSO regressions use ten-fold blocked cross-validation. Stars denote $^{*}\,p<0.1$, $^{**}\,p<0.05$, and $^{***}\,p<0.01$.}
\end{table}

In the full sample, dividend yield (\texttt{dy}) provides the strongest evidence of conditional predictability. Its value-weighted, dispersion, and long--short coefficients are all positive and individually significant, with $t$-statistics between $2.53$ and $2.64$, and their joint Wald statistic is $8.67$ ($p=0.03$). The result therefore does not depend on a particular aggregation of the firm-level characteristic.
By contrast, the full-sample signals of the other characteristics are representation specific. The value-weighted coefficient of R\&D-to-market (\texttt{rd\_mve}) is negative and significant ($t=-2.08$), and the long--short coefficient of ownership concentration (\texttt{top10hld}) is negative and marginally significant ($t=-1.75$). The three aggregations capture distinct features of the firm-level distribution, so reporting them separately distinguishes predictors that are robust across representations, such as dividend yield, from representation-specific signals, such as R\&D-to-market.

To assess the temporal stability of these findings, we split the sample at the end of 2014, following the November 2014 launch of the Shanghai--Hong Kong Stock Connect. The Stock Connect opened a direct channel for foreign institutional participation in the A-share market, so the split separates two market environments \citep{HeWangZhu2023}. 

The dividend-yield relation is stable in sign across the split, but its statistical significance is stronger in the earlier subsample. 
Before 2015, the three $t$-statistics are at least $2.18$ and the joint Wald statistic is $9.95$ ($p=0.02$). From 2015 onward, the individual coefficients are only marginally significant, and the Wald statistic falls to an insignificant $3.83$.

For the remaining characteristics, joint significance appears only after 2014. Before 2015, none of them is jointly significant, and only isolated coefficients on gross profitability, R\&D-to-market, and turnover are marginally significant. From 2015 onward, the Wald statistics of ownership concentration, six-month momentum, market beta, and share turnover are all significant at the $10\%$ level, with values between $6.29$ and $7.10$. For ownership concentration, the evidence comes from the dispersion coefficient ($t=-2.06$).

Taken together, the significant signals in Table~\ref{tab:goal3-comb} shift from valuation and fundamental characteristics before 2015, in line with the value effect in \citet{LiuStambaughYuan2019}, toward momentum, turnover, ownership concentration, and market beta after 2014. Two mechanisms documented for the Chinese market are consistent with this shift. First, foreign institutional order flow through the Stock Connect conveys information about subsequent A-share returns \citep{LundbladShiZhangZhang2026}. Informed trading by overseas investors raises price informativeness \citep{MengXiongXiaoBai2023}, which can attenuate predictability from firms' fundamentals. Second, A-share returns historically exhibited retail-driven short-term reversal rather than momentum, whereas momentum strengthens with institutional ownership \citep{XiongWang2023}. The post-2014 joint significance of momentum, turnover, and ownership concentration is thus consistent with a more institutionalized and trading-intensive market.

\section{Conclusion}

This paper reviews how LASSO methods can be used in predictive regressions with many predictors of heterogeneous persistence and illustrates their practical implications in the Chinese stock market. For high-dimensional estimation and prediction, standardizing the regressors is essential. For inference, XDlasso combines desparsification with IVX instrumentation to deliver valid $t$- and Wald tests. For variable selection in low dimensions, TAlasso restores selection consistency when stationary, unit-root, and cointegrated regressors coexist. Prediction, inference, and variable selection therefore require different forms of regularization.
The theoretical properties help guide empirical applications, and the empirical results provide new insights into the predictability of Chinese stock returns. The results show that predictor scaling and persistence are central to regularized return prediction.

\bigskip \bigskip

\bibliographystyle{chicago}
\bibliography{ref}

\begin{thebibliography}{}

\bibitem[\protect\citeauthoryear{Adamek, Smeekes, and Wilms}{Adamek et~al.}{2023}]{Adamek2023}
Adamek, R., S.~Smeekes, and I.~Wilms (2023).
\newblock Lasso inference for high-dimensional time series.
\newblock {\em Journal of Econometrics\/}~{\em 235\/}(2), 1114--1143.

\bibitem[\protect\citeauthoryear{Bickel, Ritov, and Tsybakov}{Bickel et~al.}{2009}]{BickelRitovTsybakov2009}
Bickel, P.~J., Y.~Ritov, and A.~B. Tsybakov (2009).
\newblock Simultaneous analysis of {Lasso} and {Dantzig} selector.
\newblock {\em Annals of Statistics\/}~{\em 37\/}(4), 1705--1732.

\bibitem[\protect\citeauthoryear{B{\"u}hlmann and {van de Geer}}{B{\"u}hlmann and {van de Geer}}{2011}]{BuhlmannvandeGeer2011}
B{\"u}hlmann, P. and S.~{van de Geer} (2011).
\newblock {\em Statistics for High-Dimensional Data: Methods, Theory and Applications}.
\newblock Springer.

\bibitem[\protect\citeauthoryear{Campbell and Thompson}{Campbell and Thompson}{2008}]{CampbellThompson2008}
Campbell, J.~Y. and S.~B. Thompson (2008).
\newblock Predicting excess stock returns out of sample: Can anything beat the historical average?
\newblock {\em The Review of Financial Studies\/}~{\em 21\/}(4), 1509--1531.

\bibitem[\protect\citeauthoryear{Campbell and Yogo}{Campbell and Yogo}{2006}]{CampbellYogo2006}
Campbell, J.~Y. and M.~Yogo (2006).
\newblock Efficient tests of stock return predictability.
\newblock {\em Journal of Financial Economics\/}~{\em 81\/}(1), 27--60.

\bibitem[\protect\citeauthoryear{Chen, Liao, Mei, and Shi}{Chen et~al.}{2026}]{chen2026cointegrated}
Chen, H., C.~Liao, Z.~Mei, and Z.~Shi (2026).
\newblock Cointegrated regressors: Where folded concave penalties go beyond {LASSO}.
\newblock {\em arXiv preprint arXiv:2610.14617\/}.

\bibitem[\protect\citeauthoryear{Engelberg, McLean, Pontiff, and Ringgenberg}{Engelberg et~al.}{2023}]{EngelbergMcLeanPontiffRinggenberg2023}
Engelberg, J., R.~D. McLean, J.~Pontiff, and M.~C. Ringgenberg (2023).
\newblock Do cross-sectional predictors contain systematic information?
\newblock {\em Journal of Financial and Quantitative Analysis\/}~{\em 58\/}(3), 1172--1201.

\bibitem[\protect\citeauthoryear{Fama and French}{Fama and French}{1993}]{FamaFrench1993}
Fama, E.~F. and K.~R. French (1993).
\newblock Common risk factors in the returns on stocks and bonds.
\newblock {\em Journal of Financial Economics\/}~{\em 33\/}(1), 3--56.

\bibitem[\protect\citeauthoryear{Fan and Li}{Fan and Li}{2001}]{FanLi2001}
Fan, J. and R.~Li (2001).
\newblock Variable selection via nonconcave penalized likelihood and its oracle properties.
\newblock {\em Journal of the American Statistical Association\/}~{\em 96\/}(456), 1348--1360.

\bibitem[\protect\citeauthoryear{Gao, Lee, Mei, and Shi}{Gao et~al.}{2026}]{GLMS2026}
Gao, Z., J.~H. Lee, Z.~Mei, and Z.~Shi (2026).
\newblock {LASSO} inference for high dimensional predictive regressions.
\newblock {\em Journal of Econometrics\/}~{\em 255}, 106240.

\bibitem[\protect\citeauthoryear{Goyal, Welch, and Zafirov}{Goyal et~al.}{2024}]{GoyalWelchZafirov2024}
Goyal, A., I.~Welch, and A.~Zafirov (2024).
\newblock A comprehensive 2022 look at the empirical performance of equity premium prediction.
\newblock {\em The Review of Financial Studies\/}~{\em 37\/}(11), 3490--3557.

\bibitem[\protect\citeauthoryear{Green, Hand, and Zhang}{Green et~al.}{2017}]{GreenHandZhang2017}
Green, J., J.~R.~M. Hand, and X.~F. Zhang (2017).
\newblock The characteristics that provide independent information about average {U.S.} monthly stock returns.
\newblock {\em The Review of Financial Studies\/}~{\em 30\/}(12), 4389--4436.

\bibitem[\protect\citeauthoryear{Gu, Kelly, and Xiu}{Gu et~al.}{2020}]{GuKellyXiu2020}
Gu, S., B.~Kelly, and D.~Xiu (2020).
\newblock Empirical asset pricing via machine learning.
\newblock {\em The Review of Financial Studies\/}~{\em 33\/}(5), 2223--2273.

\bibitem[\protect\citeauthoryear{He, Wang, and Zhu}{He et~al.}{2023}]{HeWangZhu2023}
He, Z., Y.~Wang, and X.~Zhu (2023).
\newblock The {Stock Connect} to {China}.
\newblock {\em AEA Papers and Proceedings\/}~{\em 113}, 125--130.

\bibitem[\protect\citeauthoryear{Hirshleifer, Hou, and Teoh}{Hirshleifer et~al.}{2009}]{HirshleiferHouTeoh2009}
Hirshleifer, D., K.~Hou, and S.~H. Teoh (2009).
\newblock Accruals, cash flows, and aggregate stock returns.
\newblock {\em Journal of Financial Economics\/}~{\em 91\/}(3), 389--406.

\bibitem[\protect\citeauthoryear{Hou, Xue, and Zhang}{Hou et~al.}{2015}]{HouXueZhang2015}
Hou, K., C.~Xue, and L.~Zhang (2015).
\newblock Digesting anomalies: An investment approach.
\newblock {\em The Review of Financial Studies\/}~{\em 28\/}(3), 650--705.

\bibitem[\protect\citeauthoryear{Jegadeesh and Titman}{Jegadeesh and Titman}{1993}]{JegadeeshTitman1993}
Jegadeesh, N. and S.~Titman (1993).
\newblock Returns to buying winners and selling losers: Implications for stock market efficiency.
\newblock {\em Journal of Finance\/}~{\em 48\/}(1), 65--91.

\bibitem[\protect\citeauthoryear{Kock}{Kock}{2016}]{Kock2016}
Kock, A.~B. (2016).
\newblock Consistent and conservative model selection with the adaptive {Lasso} in stationary and nonstationary autoregressions.
\newblock {\em Econometric Theory\/}~{\em 32\/}(1), 243--259.

\bibitem[\protect\citeauthoryear{Koo, Anderson, Seo, and Yao}{Koo et~al.}{2020}]{Koo2020}
Koo, B., H.~M. Anderson, M.~H. Seo, and W.~Yao (2020).
\newblock High-dimensional predictive regression in the presence of cointegration.
\newblock {\em Journal of Econometrics\/}~{\em 219\/}(2), 456--477.

\bibitem[\protect\citeauthoryear{Kostakis, Magdalinos, and Stamatogiannis}{Kostakis et~al.}{2015}]{KostakisMagdalinosStamatogiannis2015}
Kostakis, A., T.~Magdalinos, and M.~P. Stamatogiannis (2015).
\newblock Robust econometric inference for stock return predictability.
\newblock {\em The Review of Financial Studies\/}~{\em 28\/}(5), 1506--1553.

\bibitem[\protect\citeauthoryear{Lee, Shi, and Gao}{Lee et~al.}{2022}]{LSG2022}
Lee, J.~H., Z.~Shi, and Z.~Gao (2022).
\newblock On {LASSO} for predictive regression.
\newblock {\em Journal of Econometrics\/}~{\em 229\/}(2), 322--349.

\bibitem[\protect\citeauthoryear{Leippold, Wang, and Zhou}{Leippold et~al.}{2022}]{LeippoldWangZhou2021}
Leippold, M., Q.~Wang, and W.~Zhou (2022).
\newblock Machine learning in the {Chinese} stock market.
\newblock {\em Journal of Financial Economics\/}~{\em 145\/}(2), 64--82.

\bibitem[\protect\citeauthoryear{Liu, Stambaugh, and Yuan}{Liu et~al.}{2019}]{LiuStambaughYuan2019}
Liu, J., R.~F. Stambaugh, and Y.~Yuan (2019).
\newblock Size and value in {China}.
\newblock {\em Journal of Financial Economics\/}~{\em 134\/}(1), 48--69.

\bibitem[\protect\citeauthoryear{Liu, Zhou, and Zhu}{Liu et~al.}{2024}]{LiuZhouZhu2020}
Liu, Y., G.~Zhou, and Y.~Zhu (2024).
\newblock Trend factor in {China}: The role of large individual trading.
\newblock {\em Review of Asset Pricing Studies\/}~{\em 14\/}(2), 348--380.

\bibitem[\protect\citeauthoryear{Lundblad, Shi, Zhang, and Zhang}{Lundblad et~al.}{2026}]{LundbladShiZhangZhang2026}
Lundblad, C.~T., D.~Shi, X.~Zhang, and Z.~Zhang (2026).
\newblock Foreign capital in the {Chinese} stock market: A firm-level study.
\newblock {\em Journal of Financial and Quantitative Analysis\/}~{\em 61\/}(2), 799--840.

\bibitem[\protect\citeauthoryear{Medeiros and Mendes}{Medeiros and Mendes}{2016}]{MedeirossMendes2016}
Medeiros, M.~C. and E.~F. Mendes (2016).
\newblock $\ell_1$-regularization of high-dimensional time-series models with non-{Gaussian} and heteroskedastic errors.
\newblock {\em Journal of Econometrics\/}~{\em 191\/}(1), 255--271.

\bibitem[\protect\citeauthoryear{Mei and Shi}{Mei and Shi}{2024}]{MS2024}
Mei, Z. and Z.~Shi (2024).
\newblock On {LASSO} for high dimensional predictive regression.
\newblock {\em Journal of Econometrics\/}~{\em 242\/}(2), 105809.

\bibitem[\protect\citeauthoryear{Meinshausen and B{\"u}hlmann}{Meinshausen and B{\"u}hlmann}{2006}]{MeinshausenBuhlmann2006}
Meinshausen, N. and P.~B{\"u}hlmann (2006).
\newblock High-dimensional graphs and variable selection with the {Lasso}.
\newblock {\em Annals of Statistics\/}~{\em 34\/}(3), 1436--1462.

\bibitem[\protect\citeauthoryear{Meng, Xiong, Xiao, and Bai}{Meng et~al.}{2023}]{MengXiongXiaoBai2023}
Meng, Y., L.~Xiong, L.~Xiao, and M.~Bai (2023).
\newblock The effect of overseas investors on local market efficiency: Evidence from the {Shanghai/Shenzhen--Hong Kong} {Stock Connect}.
\newblock {\em Financial Innovation\/}~{\em 9\/}(1), 42.

\bibitem[\protect\citeauthoryear{Novy-Marx}{Novy-Marx}{2013}]{NovyMarx2013}
Novy-Marx, R. (2013).
\newblock The other side of value: The gross profitability premium.
\newblock {\em Journal of Financial Economics\/}~{\em 108\/}(1), 1--28.

\bibitem[\protect\citeauthoryear{Pan, Tang, and Xu}{Pan et~al.}{2016}]{PanTangYuXu2016}
Pan, L., Y.~Tang, and J.~Xu (2016).
\newblock Speculative trading and stock returns.
\newblock {\em Review of Finance\/}~{\em 20\/}(5), 1835--1865.

\bibitem[\protect\citeauthoryear{Phillips}{Phillips}{1986}]{Phillips1986}
Phillips, P. C.~B. (1986).
\newblock Understanding spurious regressions in econometrics.
\newblock {\em Journal of Econometrics\/}~{\em 33\/}(3), 311--340.

\bibitem[\protect\citeauthoryear{Phillips}{Phillips}{2015}]{Phillips2015}
Phillips, P. C.~B. (2015).
\newblock Pitfalls and possibilities in predictive regression.
\newblock {\em Journal of Financial Econometrics\/}~{\em 13\/}(3), 521--555.

\bibitem[\protect\citeauthoryear{Phillips and Lee}{Phillips and Lee}{2016}]{PhillipsLee2016}
Phillips, P. C.~B. and J.~H. Lee (2016).
\newblock Robust econometric inference with mixed integrated and mildly explosive regressors.
\newblock {\em Journal of Econometrics\/}~{\em 192\/}(2), 433--450.

\bibitem[\protect\citeauthoryear{Phillips and Magdalinos}{Phillips and Magdalinos}{2009}]{PhillipsMagdalinos2009}
Phillips, P. C.~B. and T.~Magdalinos (2009).
\newblock Econometric inference in the vicinity of unity.
\newblock CoFie Working Paper, Singapore Management University.

\bibitem[\protect\citeauthoryear{Smeekes and Wijler}{Smeekes and Wijler}{2018}]{SmeeeksWijler2018}
Smeekes, S. and E.~Wijler (2018).
\newblock Macroeconomic forecasting using penalized regression methods.
\newblock {\em International Journal of Forecasting\/}~{\em 34\/}(3), 408--430.

\bibitem[\protect\citeauthoryear{Smeekes and Wijler}{Smeekes and Wijler}{2021}]{SmeeeksWijler2021}
Smeekes, S. and E.~Wijler (2021).
\newblock An automated approach towards sparse single-equation cointegration modelling.
\newblock {\em Journal of Econometrics\/}~{\em 221\/}(1), 247--276.

\bibitem[\protect\citeauthoryear{Stambaugh}{Stambaugh}{1999}]{Stambaugh1999}
Stambaugh, R.~F. (1999).
\newblock Predictive regressions.
\newblock {\em Journal of Financial Economics\/}~{\em 54\/}(3), 375--421.

\bibitem[\protect\citeauthoryear{Tibshirani}{Tibshirani}{1996}]{Tibshirani1996}
Tibshirani, R. (1996).
\newblock Regression shrinkage and selection via the {Lasso}.
\newblock {\em Journal of the Royal Statistical Society: Series B\/}~{\em 58\/}(1), 267--288.

\bibitem[\protect\citeauthoryear{{van de Geer}, B{\"u}hlmann, Ritov, and Dezeure}{{van de Geer} et~al.}{2014}]{vandeGeer2014}
{van de Geer}, S., P.~B{\"u}hlmann, Y.~Ritov, and R.~Dezeure (2014).
\newblock On asymptotically optimal confidence regions and tests for high-dimensional models.
\newblock {\em Annals of Statistics\/}~{\em 42\/}(3), 1166--1202.

\bibitem[\protect\citeauthoryear{Welch and Goyal}{Welch and Goyal}{2008}]{WelchGoyal2008}
Welch, I. and A.~Goyal (2008).
\newblock A comprehensive look at the empirical performance of equity premium prediction.
\newblock {\em The Review of Financial Studies\/}~{\em 21\/}(4), 1455--1508.

\bibitem[\protect\citeauthoryear{Xiong and Wang}{Xiong and Wang}{2023}]{XiongWang2023}
Xiong, T. and P.~Wang (2023).
\newblock Institutional ownership and momentum in the {Chinese} {A}-share market.
\newblock {\em Pacific-Basin Finance Journal\/}~{\em 79}, 102020.

\bibitem[\protect\citeauthoryear{Zhang}{Zhang}{2010}]{Zhang2010}
Zhang, C.-H. (2010).
\newblock Nearly unbiased variable selection under minimax concave penalty.
\newblock {\em Annals of Statistics\/}~{\em 38\/}(2), 894--942.

\bibitem[\protect\citeauthoryear{Zhang and Zhang}{Zhang and Zhang}{2014}]{ZhangZhang2014}
Zhang, C.-H. and S.~S. Zhang (2014).
\newblock Confidence intervals for low dimensional parameters in high dimensional linear models.
\newblock {\em Journal of the Royal Statistical Society: Series B\/}~{\em 76\/}(1), 217--242.

\bibitem[\protect\citeauthoryear{Zhao and Yu}{Zhao and Yu}{2006}]{ZhaoYu2006}
Zhao, P. and B.~Yu (2006).
\newblock On model selection consistency of {Lasso}.
\newblock {\em Journal of Machine Learning Research\/}~{\em 7}, 2541--2563.

\bibitem[\protect\citeauthoryear{Zou}{Zou}{2006}]{Zou2006}
Zou, H. (2006).
\newblock The adaptive {Lasso} and its oracle properties.
\newblock {\em Journal of the American Statistical Association\/}~{\em 101\/}(476), 1418--1429.

\end{thebibliography}




\end{document}